\documentclass[trackchanges]{aastex701}

\usepackage{tikz}
\usepackage{mathtools}
\usepackage{xcolor}
\usetikzlibrary{arrows.meta, positioning}

\usepackage{appendix}

\newcommand{\val}[1]{#1}

\newif\ifDESI
\DESItrue       % <-- set to \DESIfalse to remove DESI DR2 everywhere

\newcommand{\Lpre}{\textup{I}}     % Larena template metric
\newcommand{\Cpre}{\textup{II}}    % curvature-matched template metric
\newcommand{\Rpre}{\textup{III}}   % statistical-homogeneity prescription
\begin{document}

\title{Can Relativistic Averaging Mimic Dark Energy? Light Propagation and Late-Time Tests of Buchert Scaling Cosmologies}

\author[orcid=0000-0001-5498-1228]{Zahra Davari}
\affiliation{School of Physics, Korea Institute for Advanced Study (KIAS),\\85 Hoegiro, Dongdaemun-gu, Seoul, 02455, Republic of Korea}
\email[show]{zahradavari@kias.re.kr}

\author[orcid=0000-0001-8227-9516]{Stephen Appleby}
\affiliation{School of Physics, Korea Institute for Advanced Study (KIAS),\\85 Hoegiro, Dongdaemun-gu, Seoul, 02455, Republic of Korea}
\email[show]{stephen@kias.re.kr}

%--------------------------------------------------------------------
\begin{abstract}
We test Buchert scaling cosmologies against late-time observations and
quantify how the inferred constraints depend on the mapping between
averaged dynamics and light-cone observables. We consider coupled
scaling solutions in which the kinematical backreaction and averaged
spatial curvature evolve with scaling index $n$, and compare three
light-propagation prescriptions: (\Lpre) the evolving-curvature
template metric of \citet{Larena:2008be}; (\Cpre) a curvature-matched
template metric; and (\Rpre) the statistical-homogeneity prescription
of \citet{Rasanen:2008be}. We show that (\Lpre) does not recover the
$n=-2$ open-FLRW limit, whereas (\Cpre) and (\Rpre) do. Combining
cosmic chronometers, PantheonPlus supernovae and angular BAO, we find
$n=-0.68\pm0.26$ (\Lpre), $n=-0.65\pm0.27$ (\Cpre), and
$n=-0.36\pm0.35$ (\Rpre). Thus, $n=0$ is disfavoured at
$2.4$--$2.6\sigma$ in the template prescriptions but is consistent
with the statistical-homogeneity result. All three achieve comparable
minimum $\chi^2$ to flat $\Lambda$CDM.
\ifDESI
As a conditional consistency test using compressed DESI DR2 BAO, the inferred matter fractions differ from the principal combination by $4.1\sigma$ and $2.6\sigma$ for (\Lpre) and (\Cpre), respectively, while remaining consistent under (\Rpre).
\fi
The template correction to the cosmic-chronometer observable reaches
$14$--$16\%$ at $z\simeq2$. These results show that current constraints
on scaling cosmologies are sensitive at the level of their statistical
uncertainties to how the averaged dynamics are mapped onto the light
cone.
\end{abstract}


%%%%%%%%%%%%%%%%%%%%%%%%%%%%%%%%%%%%%%%%%%%%%%%%%%%%%
\section{Introduction}\label{sec:intro}

The late-time acceleration of the Universe, first inferred from Type~Ia
supernovae \citep{SupernovaSearchTeam:1998fmf,SupernovaCosmologyProject:1998vns},
is attributed within the standard Friedmann--Lema\^{\i}tre--Robertson--Walker
(FLRW) framework to a cosmological constant $\Lambda$. The resulting $\Lambda$CDM model successfully describes
a wide range of cosmological observations. Its physical origin,
however, remains unknown. Moreover, the FLRW description assumes that
the large-scale evolution of the Universe can be represented by an
exactly homogeneous and isotropic geometry, whereas the late-time
matter distribution is highly inhomogeneous.

Because the Einstein equations are nonlinear, spatial averaging and
time evolution do not generally commute. In Buchert's scalar averaging
formalism, the resulting effective evolution equations contain the
kinematical backreaction, arising from fluctuations in the local
expansion and shear, dynamically coupled to the averaged spatial
curvature. This has motivated investigations of whether relativistic
averaging can contribute to, or reproduce, the observed late-time
acceleration without a fundamental dark-energy component
\citep{Buchert:1999er,Buchert:2001sa,Buchert:2007ik}.

Among the solutions of Buchert's averaged equations, the scaling
solutions provide a simple phenomenological class in which the averaged
curvature and kinematical backreaction evolve as powers of the volume
scale factor, parametrised by a scaling index $n$
\citep{Larena:2008be,Desgrange:2019npu}. In the coupled branch, their
combined contribution behaves at the level of the averaged expansion
as an effective fluid whose equation of state is fixed by $n$.
The case $n=0$ gives a cosmological-constant-like contribution to the
averaged expansion, $n=-1$ corresponds to the leading-order
perturbative scaling \citep{Li:2007ci,Larena:2008be}, and at $n=-2$
the kinematical backreaction vanishes and the averaged expansion
reduces to that of an open FLRW model. The latter therefore provides
a useful consistency limit for connecting the averaged dynamics to
observations.

Previous studies have obtained acceptable fits of scaling solutions to
supernova and expansion-rate data
\citep{Larena:2008be,Desgrange:2019npu,Cao:2017wlq}, mostly using
earlier datasets. An observational test, however, requires an
additional ingredient that is not fixed by the Buchert equations: a
prescription mapping the averaged dynamics onto the past light cone.
Away from FLRW, the relations between the volume scale factor,
observed redshift, cosmological distances and differential redshift
observables need not retain their standard form.

Several prescriptions for this mapping have been proposed.
\citet{Larena:2008be} introduced an evolving-curvature template metric,
in which redshifts and distances are obtained from null geodesics of
an effective geometry; alternative normalisations and interpretations
of this geometry have since been discussed
\citep{Heinesen:2020sre,Yao:2022znd}. Alternatively,
\citet{Rasanen:2008be} derived light-propagation relations for
statistically homogeneous and isotropic dust universes. Under the
assumptions of statistical homogeneity, slowly evolving structures and
negligible null shear, the mean redshift satisfies
$1+z\simeq1/a_{\mathcal D}$, while the angular diameter distance is
determined by the averaged expansion rate and matter density. The
consequences for differential redshift observables have also been
discussed by \citet{Koksbang:2021qqc}; see also \citet{Rosenthal:2008hk}.

In this work we compare three prescriptions within the same Buchert
scaling dynamics: (\Lpre) the original evolving-curvature template
metric; (\Cpre) a curvature-matched template metric; and (\Rpre) the
statistical-homogeneity prescription of \citet{Rasanen:2008be}.
Prescription~\Lpre\ imposes two normalisation conditions with only one
rescaling freedom available, and as a result fails to recover the
open-FLRW limit at $n=-2$. Prescription~\Cpre\ matches the template
curvature to the averaged Buchert curvature, a normalisation equivalent
to that of \citet{Heinesen:2020sre}, and recovers this limit.
Prescription~\Rpre\ also recovers it, but rests on different physical
assumptions. The template prescriptions favour $n<0$ at
$2.4$--$2.6\sigma$, whereas \Rpre\ is consistent with $n=0$, although
all three fit the data equally well.

We constrain the models using cosmic chronometers (CC)
\citep{Moresco:2016mzx,Moresco:2022phi}, PantheonPlus Type~Ia
supernovae \citep{Scolnic:2021amr,Brout:2022vxf}, and angular BAO
measurements \citep{Kumar:2026kbo}. We use angular BAO in the principal
combination because it reduces dependence on the fiducial
three-dimensional distance--redshift conversion entering standard
compressed BAO measurements.
\ifDESI
We additionally use compressed DESI DR2 BAO measurements
\citep{DESI:2025zgx} as a separate consistency test, noting their
fiducial-FLRW compression.
\fi

The paper is organised as follows. Section~\ref{sec2} introduces the
scaling model, the three light-propagation prescriptions and their
observables. Section~\ref{sec3} describes the data and likelihoods.
Section~\ref{sec4} presents our constraints and model-comparison
results, Section~\ref{sec:previous} compares our results with previous
studies, and Section~\ref{sec5} summarises our conclusions.
%=============================================================
\section{The Scaling Backreaction Cosmology}\label{sec2}
%=============================================================
\subsection{Buchert Averaging and Scaling Solutions}\label{sec:buchert}

Buchert's scalar averaging formalism
\citep{Buchert:1999er,Buchert:2001sa} provides effective large-scale
evolution equations for an inhomogeneous universe without assuming an
exact FLRW geometry, by averaging scalar quantities over a comoving
spatial domain $\mathcal D$ rather than smoothing the spacetime metric
itself. For any scalar $\Psi$, the spatial average is defined as
\begin{equation}
\langle\Psi\rangle_{\mathcal D}\equiv
\frac{1}{V_{\mathcal D}}\int_{\mathcal D}\Psi\,dV,
\qquad
V_{\mathcal D}\equiv\int_{\mathcal D}dV .
\end{equation}
The evolution of the domain volume defines the volume scale factor
\begin{equation}
a_{\mathcal D}(t)\equiv
\left[\frac{V_{\mathcal D}(t)}{V_{\mathcal D}(t_0)}\right]^{1/3},
\end{equation}
normalised so that $a_{\mathcal D0}\equiv a_{\mathcal D}(t_0)=1$ at
the present epoch. The corresponding domain expansion rate is
\begin{equation}
H_{\mathcal D}\equiv\frac{\dot a_{\mathcal D}}{a_{\mathcal D}}
=\frac{1}{3}\langle\Theta\rangle_{\mathcal D},
\end{equation}
where $\Theta\equiv\nabla_\mu u^\mu$ is the local expansion scalar of
the irrotational dust four-velocity $u^\mu$. Thus, $a_{\mathcal D}$
characterises the volume expansion of the averaging domain and should
not, in general, be identified with the scale factor of an FLRW
spacetime.

Averaging the scalar parts of the Einstein equations for irrotational
dust gives the effective Hamiltonian constraint and Raychaudhuri
equation
\begin{align}
3\left(\frac{\dot a_{\mathcal D}}{a_{\mathcal D}}\right)^2
&=8\pi G\langle\rho_d\rangle_{\mathcal D}
-\frac{1}{2}\langle\mathcal R\rangle_{\mathcal D}
-\frac{1}{2}\mathcal Q_{\mathcal D},
\label{eq:eff-Friedmann-1}\\
3\frac{\ddot a_{\mathcal D}}{a_{\mathcal D}}
&=-4\pi G\langle\rho_d\rangle_{\mathcal D}
+\mathcal Q_{\mathcal D},
\label{eq:eff-Friedmann-2}
\end{align}
where $\langle\mathcal R\rangle_{\mathcal D}$ is the averaged
three-dimensional Ricci scalar and
\begin{equation}
\mathcal Q_{\mathcal D}
=\frac{2}{3}\left(\langle\Theta^2\rangle_{\mathcal D}
-\langle\Theta\rangle_{\mathcal D}^2\right)
-2\langle\sigma^2\rangle_{\mathcal D}
\label{eq:QD}
\end{equation}
is the kinematical backreaction, with
$\sigma^2\equiv\tfrac12\sigma_{ij}\sigma^{ij}$
\citep{Buchert:1999er}. The first term in Equation~(\ref{eq:QD}) measures fluctuations in the
local expansion, while the second represents the shear contribution.
For $\Lambda=0$, Equation~(\ref{eq:eff-Friedmann-2}) shows that
accelerated volume expansion requires
$\mathcal Q_{\mathcal D}>4\pi G\langle\rho_d\rangle_{\mathcal D}$.

The averaged curvature and kinematical backreaction are not
independent. Their evolution is coupled through the integrability
condition
\begin{equation}\label{eq:integrability}
\frac{1}{a_{\mathcal D}^{6}}
\left(\mathcal Q_{\mathcal D}\,a_{\mathcal D}^{6}\right)^{\!\cdot}
+\frac{1}{a_{\mathcal D}^{2}}
\left(\langle\mathcal R\rangle_{\mathcal D}\,a_{\mathcal D}^{2}\right)^{\!\cdot}
=0,
\end{equation}
together with the dust conservation law
$\langle\rho_d\rangle_{\mathcal D}
=\langle\rho_d\rangle_{\mathcal D0}\,a_{\mathcal D}^{-3}$. The Buchert
equations do not by themselves provide separate evolution equations
for $\mathcal Q_{\mathcal D}$ and $\langle\mathcal R\rangle_{\mathcal D}$,
so an additional closure condition is required. Following
\citet{Larena:2008be,Desgrange:2019npu}, we consider the
\emph{scaling solutions}
\begin{equation}
\mathcal Q_{\mathcal D}=\mathcal Q_{\mathcal D0}\,a_{\mathcal D}^{p},
\qquad
\langle\mathcal R\rangle_{\mathcal D}
=\langle\mathcal R\rangle_{\mathcal D0}\,a_{\mathcal D}^{n},
\label{eq:scaling_ansatz}
\end{equation}
where $p$ and $n$ are constant scaling indices. This power-law ansatz
closes the averaged system and should be regarded as a
phenomenological subclass of Buchert solutions rather than a generic
consequence of the averaging formalism.

For the ansatz (\ref{eq:scaling_ansatz}),
$(a_{\mathcal D}^{6}\mathcal Q_{\mathcal D})^{\cdot}/a_{\mathcal D}^{6}
=(p+6)H_{\mathcal D}\mathcal Q_{\mathcal D}$ and
$(a_{\mathcal D}^{2}\langle\mathcal R\rangle_{\mathcal D})^{\cdot}/a_{\mathcal D}^{2}
=(n+2)H_{\mathcal D}\langle\mathcal R\rangle_{\mathcal D}$, so the
integrability condition becomes
\begin{equation}
(p+6)\,\mathcal Q_{\mathcal D}+(n+2)\,\langle\mathcal R\rangle_{\mathcal D}=0.
\label{eq:scaling_integrability}
\end{equation}
For generic non-zero amplitudes, this relation admits two classes of
scaling behaviour. If the two quantities scale with different powers,
their coefficients must vanish separately, giving the quasi-FLRW branch
$(n,p)=(-2,-6)$, in which curvature and backreaction evolve
independently. Alternatively, they scale with the same power, $p=n$,
which yields the coupled branch
\begin{equation}
\mathcal Q_{\mathcal D}=-\frac{n+2}{n+6}\,
\langle\mathcal R\rangle_{\mathcal D},
\qquad n\neq-6.
\label{eq:Qscaling}
\end{equation}
We adopt the coupled branch throughout this work. Within this
branch, the relative amplitude of curvature and backreaction is fixed by
the integrability condition: the two cannot be varied independently,
and together they determine the effective expansion history
$H_{\mathcal D}(a_{\mathcal D})$. We therefore refer to them collectively
as the curvature--backreaction sector.

We define the effective density parameters
\begin{equation}
\Omega_{m}^{\mathcal D}
\equiv\frac{8\pi G\langle\rho_d\rangle_{\mathcal D}}{3H_{\mathcal D}^2},
\qquad
\Omega_{\mathcal R}^{\mathcal D}
\equiv-\frac{\langle\mathcal R\rangle_{\mathcal D}}{6H_{\mathcal D}^2},
\qquad
\Omega_{\mathcal Q}^{\mathcal D}
\equiv-\frac{\mathcal Q_{\mathcal D}}{6H_{\mathcal D}^2},
\label{eq:Omega}
\end{equation}
and the combined curvature--backreaction parameter
\begin{equation}
\Omega_X^{\mathcal D}\equiv
\Omega_{\mathcal R}^{\mathcal D}+\Omega_{\mathcal Q}^{\mathcal D}.
\label{eq:OmegaX_def}
\end{equation}
For $\Lambda=0$, the Hamiltonian constraint (\ref{eq:eff-Friedmann-1})
gives $\Omega_m^{\mathcal D}+\Omega_X^{\mathcal D}=1$.
Equation~(\ref{eq:Qscaling}) gives $\Omega_{\mathcal Q}^{\mathcal D}=-\frac{n+2}{n+6}\,\Omega_{\mathcal R}^{\mathcal D}$, so that
\begin{equation}
\Omega_{\mathcal R}^{\mathcal D}=\frac{n+6}{4}\,\Omega_X^{\mathcal D},
\qquad
\Omega_{\mathcal Q}^{\mathcal D}=-\frac{n+2}{4}\,\Omega_X^{\mathcal D}.
\label{eq:OmegaR_OmegaX}
\end{equation}

Hereafter, we denote the combined curvature--backreaction sector by
$X$. We set $\Lambda=0$ throughout, so that any effective
dark-energy-like contribution to the averaged expansion arises from
this sector. The corresponding expansion history is
\begin{equation}
H_{\mathcal D}^{2}(a_{\mathcal D})
=H_{\mathcal D0}^{2}
\left[\Omega_{m0}^{\mathcal D}a_{\mathcal D}^{-3}
+\Omega_{X0}^{\mathcal D}a_{\mathcal D}^{n}\right],
%\new{\equiv H_{\mathcal D0}^{2}E^{2}(a_{\mathcal D})},
\label{eq:HS}
\end{equation}
with $\Omega_{X0}^{\mathcal D}=1-\Omega_{m0}^{\mathcal D}$. At the level
of the averaged expansion dynamics, the $X$ sector can be represented
by an effective fluid with constant equation-of-state parameter
\begin{equation}
w_X^{\mathcal D}=-\frac{n+3}{3}.
\label{eq:wX}
\end{equation}
Thus, $n=0$ corresponds to a cosmological-constant-like contribution,
$w_X^{\mathcal D}=-1$; $n=-3$ to dust-like behaviour,
$w_X^{\mathcal D}=0$; $n=-2$ to curvature-like behaviour,
$w_X^{\mathcal D}=-1/3$; and $n=-1$ to the leading-order perturbative
backreaction scaling \citep{Li:2007ci,Larena:2008be}.

At $n=-2$, Equation~(\ref{eq:Qscaling}) gives
$\mathcal Q_{\mathcal D}=0$ and
$\langle\mathcal R\rangle_{\mathcal D}\propto a_{\mathcal D}^{-2}$
(distinct from the separate quasi-FLRW branch $(n,p)=(-2,-6)$), and Equation~(\ref{eq:HS}) becomes
\begin{equation}
H_{\mathcal D}^{2}=H_{\mathcal D0}^{2}
\left[\Omega_{m0}^{\mathcal D}a_{\mathcal D}^{-3}
+\Omega_{X0}^{\mathcal D}a_{\mathcal D}^{-2}\right].
\label{eq:nminus2_FLRW}
\end{equation}
For the parameter domain considered here, $\Omega_{X0}^{\mathcal D}>0$,
this is exactly the expansion law of an open FLRW model with
$\Omega_{k0}=\Omega_{X0}^{\mathcal D}$. Moreover,
Equation~(\ref{eq:OmegaR_OmegaX}) then gives
$\Omega^{\mathcal D}_{\mathcal R0}=\Omega^{\mathcal D}_{X0}=\Omega_{k0}$:
the averaged curvature coincides with the FLRW curvature of this model.
This special case therefore provides a sharp consistency test for the
light-propagation prescriptions discussed in Section~\ref{sec:light}:
a prescription intended to reproduce the corresponding FLRW observables
should recover the standard open-FLRW relations in this limit.

The effective deceleration parameter is
\begin{equation}
\begin{split}
q^{\mathcal D}
&\equiv-\frac{\ddot a_{\mathcal D}}{a_{\mathcal D}H_{\mathcal D}^{2}}
=\frac{1}{2}\Omega_m^{\mathcal D}+2\Omega_{\mathcal Q}^{\mathcal D}
=\frac{\Omega_m^{\mathcal D}-(n+2)\Omega_X^{\mathcal D}}{2}=\frac{\Omega_{m0}^{\mathcal D}
-(n+2)\,\Omega_{X0}^{\mathcal D}\,a_{\mathcal D}^{\,n+3}}
{2\left[\Omega_{m0}^{\mathcal D}
+\Omega_{X0}^{\mathcal D}\,a_{\mathcal D}^{\,n+3}\right]}.
\end{split}
\label{eq:qD}
\end{equation}
The second equality follows directly from the averaged Raychaudhuri
equation~(\ref{eq:eff-Friedmann-2}), while the remaining forms use
Equations~(\ref{eq:Omega}), (\ref{eq:OmegaR_OmegaX}) and (\ref{eq:HS}).
The corresponding acceleration condition, present-day deceleration
parameter and critical scaling index $n^*$ are summarised in
Appendix~\ref{app:qD}.
Equations~(\ref{eq:HS})--(\ref{eq:qD}) are common to all three
prescriptions considered below.
%=============================================================
\subsection{Light Propagation: Three Prescriptions}\label{sec:light}
%=============================================================
Buchert's formalism determines the averaged expansion history
$H_{\mathcal D}(a_{\mathcal D})$ but does not by itself specify how
that averaged dynamics is mapped onto light-cone observables. A
comparison with observations therefore requires an additional
prescription relating $a_{\mathcal D}$ to the observed redshift,
cosmological distances and differential redshift observables such as
the cosmic-chronometer rate. We consider three such prescriptions,
summarised in Table~\ref{tab:prescriptions}: the Larena template metric
(\Lpre), a curvature-matched template metric (\Cpre), and the
statistical-homogeneity prescription (\Rpre).
 %-------------------------------------------------------------
\subsubsection{Prescription \Lpre: Larena Template Metric}
\label{sec:template}\label{sec:issues}

To connect the averaged dynamics to light-cone observables,
\citet{Larena:2008be} \citep[see also][]{Desgrange:2019npu} represent
the averaged spatial geometry at each cosmic time by a
constant-curvature hypersurface while allowing its curvature to evolve
from one hypersurface to the next. The resulting \emph{template metric}
is
\begin{equation}\label{eq:template_metric}
ds^{2}_{\mathcal D}=-c^2dt^{2}
+L^{2}a_{\mathcal D}^{2}(t)
\left[\frac{dr_{\mathcal D}^{2}}{1-\kappa_{\mathcal D}(t)\,r_{\mathcal D}^{2}}
+r_{\mathcal D}^{2}d\Omega^{2}\right],
\end{equation}
where $r_{\mathcal D}$ is dimensionless, $L$ is a constant length scale,
and the dimensionless curvature parameter $\kappa_{\mathcal D}$ evolves
with the averaged dynamics. The observed redshift, defined by the
photon energy measured by comoving observers and normalised at the
observer, is
\begin{equation}
1+z_{\mathcal D}=\frac{\hat k^{0}(a_{\mathcal D})}{a_{\mathcal D}},
\label{eq:redshift}
\end{equation}
where $\hat k^{0}$ is the normalised temporal component of the photon
wave vector; besides the volume-expansion factor
$a_{\mathcal D}^{-1}$, the redshift thus contains a contribution from
photon propagation through the evolving template geometry. With
$L=c/H_{\mathcal D0}$, as adopted for both template prescriptions,
the radial null geodesics obey
\begin{align}
\frac{d\hat k^{0}}{da_{\mathcal D}}
&=-\hat k^{0}\,\frac{r_{\mathcal D}^{2}}{2(1-\kappa_{\mathcal D}r_{\mathcal D}^{2})}
\frac{d\kappa_{\mathcal D}}{da_{\mathcal D}},
\label{eq:khat}\\
\frac{dr_{\mathcal D}}{da_{\mathcal D}}
&=-\frac{H_{\mathcal D0}}{a_{\mathcal D}^{2}H_{\mathcal D}(a_{\mathcal D})}
\sqrt{1-\kappa_{\mathcal D}r_{\mathcal D}^{2}},
\label{eq:rD}
\end{align}
with $r_{\mathcal D}(1)=0$ and $\hat k^{0}(1)=1$. When
$\kappa_{\mathcal D}$ evolves, $\hat k^{0}$ is not constant and the
redshift relation departs from $1+z=a_{\mathcal D}^{-1}$; for the
parameter region relevant here ($\kappa_{\mathcal D}\propto-a_{\mathcal D}^{n+2}$
with $n>-2$), $d\kappa_{\mathcal D}/da_{\mathcal D}<0$ and hence
$\hat k^{0}<1$ on the past light cone (for $-3<n<-2$ the sign is reversed
and $\hat k^0>1$). 

\citet{Larena:2008be} relate the template curvature to the averaged
scalar curvature through
\begin{equation}
\kappa^{\rm L}_{\mathcal D}(t)\equiv
\frac{\langle\mathcal R\rangle_{\mathcal D}(t)}
{|\langle\mathcal R\rangle_{\mathcal D0}|}\,a_{\mathcal D}^{2}(t),
\label{eq:kappaLarena_def}
\end{equation}
which for the coupled scaling solutions,
$\langle\mathcal R\rangle_{\mathcal D}\propto a_{\mathcal D}^{n}$, gives
\begin{equation}\label{eq:kappaLarena}
\kappa^{\rm L}_{\mathcal D}(a_{\mathcal D})
=-\mathrm{sign}\!\left[(n+6)\Omega_{X0}^{\mathcal D}\right]a_{\mathcal D}^{\,n+2},
\qquad |\kappa^{\rm L}_{\mathcal D0}|=1 .
\end{equation}
This normalisation has two consequences that motivate the alternative
template prescription below.

\textit{(a) Curvature normalisation.} The spatial part of
Equation~(\ref{eq:template_metric}) is invariant under
$(r_{\mathcal D},\kappa_{\mathcal D},L)\to(\lambda r_{\mathcal D},\kappa_{\mathcal D}/\lambda^{2},L/\lambda)$,
so there is a single rescaling freedom. It may be used either to set
$|\kappa_{\mathcal D0}|=1$, in which case $L$ is the present curvature
radius, or to set $L=c/H_{\mathcal D0}$, in which case
$\kappa_{\mathcal D0}$ is fixed by the present curvature
\citep[e.g.][]{Carroll:2004st}. Prescription \Lpre\ imposes both $|\kappa_{\mathcal D0}|=1$ and $L=c/H_{\mathcal D0}$.
Since a template slice has scalar curvature
${}^{(3)}\!R_{\rm TM}=6\kappa_{\mathcal D}/(L^2a_{\mathcal D}^{2})$ and
$\langle\mathcal R\rangle_{\mathcal D0}
=-6H_{\mathcal D0}^{2}\Omega_{\mathcal R0}^{\mathcal D}/c^2$, one finds
\begin{equation}
\frac{{}^{(3)}\!R_{\rm TM}}{\langle\mathcal R\rangle_{\mathcal D}}
=\frac{1}{|\Omega_{\mathcal R0}^{\mathcal D}|}
=\frac{1}{\Omega_{\mathcal R0}^{\mathcal D}}
\qquad(\Omega_{\mathcal R0}^{\mathcal D}>0),
\label{eq:ratio}
\end{equation}
the second form holding within the parameter domain adopted here. The
sign and time dependence of the averaged curvature are thus transferred
to the template slices, but its magnitude is matched only if
$\Omega_{\mathcal R0}^{\mathcal D}=1$.

\textit{(b) The $n=-2$ FLRW consistency limit.} At $n=-2$ the averaged
expansion law is exactly that of an open FLRW model with
$\Omega_{k0}=\Omega_{X0}^{\mathcal D}$ (Section~\ref{sec:buchert}),
whereas Equation~(\ref{eq:kappaLarena}) gives $\kappa_{\mathcal D}=-1$,
which for $L=c/H_{\mathcal D0}$ is the curvature of an open FLRW model
with $\Omega_{k0}=1$. The open-FLRW light-cone relations are therefore not recovered unless
$\Omega_{X0}^{\mathcal D}=1$; \citet{Larena:2008be} note that the FLRW
case is recovered only formally with this choice.
%-------------------------------------------------------------
\subsubsection{Prescription \Cpre: Curvature-Matched Template Metric}
\label{sec:presc2}
Both problems can be remedied within the template-metric description.
We keep Equations~(\ref{eq:template_metric})--(\ref{eq:rD}) with
$L=c/H_{\mathcal D0}$, but require the scalar curvature of each template
hypersurface to equal the averaged Buchert curvature,
${}^{(3)}\!R_{\rm TM}(t)=\langle\mathcal R\rangle_{\mathcal D}(t)$.
This fixes
\begin{equation}
\kappa^{\rm C}_{\mathcal D}(t)
=\frac{c^2\langle\mathcal R\rangle_{\mathcal D}(t)\,a_{\mathcal D}^{2}(t)}{6H^2_{\mathcal D0}}
=-\,\Omega^{\mathcal D}_{\mathcal R0}\,a_{\mathcal D}^{\,n+2}
=-\frac{(n+6)\,\Omega^{\mathcal D}_{X0}}{4}\,a_{\mathcal D}^{\,n+2}.
\label{eq:kappaC}
\end{equation}
At $n=-2$, $\Omega^{\mathcal D}_{\mathcal R0}=\Omega^{\mathcal D}_{X0}$
and $\kappa^{\rm C}_{\mathcal D}=-\Omega^{\mathcal D}_{X0}$, the standard
open-FLRW curvature for $L=c/H_{\mathcal D0}$, so the FLRW consistency
limit is recovered. Within our priors, $\Omega^{\mathcal D}_{X0}>0$ and $n>-6$, so
$\Omega^{\mathcal D}_{\mathcal R0}>0$ and
$\kappa^{\rm C}_{\mathcal D}<0$. This normalisation is related by a
radial rescaling to the convention of \citet{Heinesen:2020sre}, in which
$|\kappa_{\mathcal D0}|=1$ and $L$ is the curvature radius; the two give
identical observables (Appendix~\ref{app:kappa}). Both template
prescriptions can therefore be written as
\begin{equation}
\kappa_{\mathcal D}(a_{\mathcal D})=-k_s\,a^{\,n+2}_{\mathcal D},\qquad
k_s=\begin{cases}\mathrm{sign}[(n+6)\Omega^{\mathcal D}_{X0}] & (\Lpre),\\
\Omega^{\mathcal D}_{\mathcal R0} & (\Cpre),\end{cases}
\label{eq:ks}
\end{equation}
within the parameter domain considered here. They share the time
dependence of the template curvature and differ only in its amplitude
$k_s$, which controls the strength of the curvature-induced corrections
to the redshift and distance relations.

%-------------------------------------------------------------
\subsubsection{Prescription \Rpre: Statistical Homogeneity}
\label{sec:presc3}
A different approach relates the averaged expansion directly to
observed redshifts and distances, without an effective template metric.
\citet{Rasanen:2008be} considered light propagation in an irrotational
dust spacetime that is statistically homogeneous and isotropic and
whose structures evolve slowly compared with the light-crossing time of
the homogeneity scale. Under these assumptions, fluctuations in the local expansion rate and projected shear average along sufficiently long light rays, yielding
the mean redshift relation
\begin{equation}
1+z\simeq\frac{1}{a_{\mathcal D}} .
\label{eq:zR}
\end{equation}
Related averaged-redshift relations have been applied to relativistic
averaging and to differential redshift observables by
\citet{Heinesen:2020sre} and \citet{Koksbang:2021qqc}. Neglecting the
null-geodesic shear, the mean angular diameter distance obeys
\begin{equation}
H_{\mathcal D}\frac{d}{dz}\!\left[(1+z)^2H_{\mathcal D}\frac{dD_A}{dz}\right]
=-4\pi G\rho_0(1+z)^3D_A ,
\label{eq:rasanen38}
\end{equation}
with $D_A(0)=0$ and $dD_A/dz|_{0}=c/H_{\mathcal D0}$. Within these
assumptions, the averaged curvature does not enter the distance
relation as an independent FLRW-like curvature term; its influence is
encoded in $H_{\mathcal D}(z)$, and no template curvature is introduced.
This is the essential difference from prescriptions \Lpre\ and \Cpre.
For the coupled scaling branch, Equation~(\ref{eq:rasanen38}) can be
recast (Appendix~\ref{app:rasanen}) as
\begin{equation}
\frac{d^2\mathcal D}{dv^2}
=-\frac{n}{2}\,\Omega^{\mathcal D}_{X0}\,\frac{H^2_{\mathcal D0}}{c^2}\,
(1+z)^{-(n+2)}\,\mathcal D,
\qquad \mathcal D\equiv(1+z)D_A,\quad d v \equiv \frac{c\,dz}{H_{\mathcal D}} ,
\label{eq:rasanen40}
\end{equation}
which makes the two consistency limits transparent. For $n=-2$,
$\mathcal Q_{\mathcal D}=0$ and
$\Omega^{\mathcal D}_{\mathcal R0}=\Omega^{\mathcal D}_{X0}$, and the
distance relation reduces to that of the corresponding open FLRW model.
For $n=0$, $H_{\mathcal D}(z)$ coincides with the flat-$\Lambda$CDM
expansion history and $d^2\mathcal D/dv^2=0$, so that with the above
boundary conditions the distance--redshift relation is also that of
flat $\Lambda$CDM; prescription \Rpre\ therefore nests flat
$\Lambda$CDM for the background observables considered here. Notably,
at $n=0$ the averaged curvature does not vanish,
$\Omega^{\mathcal D}_{\mathcal R0}=\tfrac32\Omega^{\mathcal D}_{X0}$
[Equation~(\ref{eq:OmegaR_OmegaX})]. Thus, the flat-$\Lambda$CDM distances arise from the light-propagation
prescription, not from vanishing averaged curvature. The physical
assumptions underlying this prescription should be distinguished from
the effective-geometric assumptions of the two template prescriptions.
%=============================================================
\subsection{Cosmological Observables}\label{sec:observables}
%=============================================================
Table~\ref{tab:prescriptions} summarises the observable relations
in the three prescriptions, derived below. All three share the averaged
expansion history $H_{\mathcal D}(a_{\mathcal D})$ but differ in the
mapping between $a_{\mathcal D}$ and the observed redshift, and hence in
the relations between the averaged dynamics and the observables.
For the flat and non-flat $\Lambda$CDM comparison models, we use the
standard FLRW expressions for $H(z)$, $D_M(z)$, $d_L(z)$ and
$D_H(z)=c/H(z)$, with
$\theta_{\rm BAO}=(180/\pi)r_d/D_M(z)$.
\begin{table*}[t]
\centering
\caption{Summary of the three light-propagation prescriptions.
All share the averaged expansion $H_{\mathcal D}(a_{\mathcal D})$ of
Equation~(\ref{eq:HS}); in the template prescriptions
$\kappa_{\mathcal D}=-k_s a_{\mathcal D}^{n+2}$. $\tilde D_M\equiv
d_A/a_{\mathcal D}$ is the transverse comoving scale with respect to
$a_{\mathcal D}$; it equals the conventional $(1+z)d_A$ only when
$1+z=1/a_{\mathcal D}$. $\theta_{\rm BAO}$ is listed in radians; Equation~(\ref{eq:thetaTM}) gives it in degrees.}
\label{tab:prescriptions}
\renewcommand{\arraystretch}{1.35}
\setlength{\tabcolsep}{5pt}

\begin{tabular}{lccc}
\hline\hline
 & \Lpre: Larena template & \Cpre: curvature-matched template & \Rpre: statistical homogeneity \\
\hline
Geometry & template metric & template metric & no template metric \\
Curvature amplitude & $k_s=\mathrm{sign}[(n+6)\Omega^{\mathcal D}_{X0}]$ & $k_s=\Omega^{\mathcal D}_{\mathcal R0}$ & not used \\
Redshift & $1+z=\hat k^0/a_{\mathcal D}$ & $1+z=\hat k^0/a_{\mathcal D}$ & $1+z=1/a_{\mathcal D}$ \\
CC observable & $\mathcal F H_{\mathcal D}$ & $\mathcal F H_{\mathcal D}$ & $H_{\mathcal D}$ \\
$D_\perp=\tilde D_M$ & $(c/H_{\mathcal D0})\,r_{\mathcal D}$ & $(c/H_{\mathcal D0})\,r_{\mathcal D}$ & $(1+z)D_A$, Eq.~(\ref{eq:rasanen38}) \\
$d_L$ & $(1+z)\,\hat k^0\tilde D_M$ & $(1+z)\,\hat k^0\tilde D_M$ & $(1+z)\tilde D_M$ \\
$\theta_{\rm BAO}$ (radians)
& $r_d/\tilde D_M$
& $r_d/\tilde D_M$
& $r_d/\tilde D_M$ \\
\ifDESI
$D_\parallel$ & Eq.~(\ref{eq:DHTM}) & Eq.~(\ref{eq:DHTM}) & $c/H_{\mathcal D}$ \\
\fi
$n=-2$ FLRW limit & not recovered & recovered & recovered \\
$n=0$ limit & not flat $\Lambda$CDM & not flat $\Lambda$CDM & flat $\Lambda$CDM \\
\hline
\end{tabular}

\end{table*}

\subsubsection{Cosmic Chronometer Observable}\label{sec:cc_theory}
The cosmic-chronometer (CC) method constrains the differential
redshift--time observable
$H_{\rm obs}\equiv-(1+z)^{-1}dz/dt$, inferred from the relative ages of
passively evolving galaxies, rather than the domain expansion rate
$H_{\mathcal D}$ directly. In an FLRW spacetime the two coincide because
$1+z=a^{-1}$. In the template prescriptions (\Lpre\ and \Cpre),
taking the logarithm of Equation~(\ref{eq:redshift}) and differentiating
with respect to cosmic time along the past light cone gives
\begin{equation}
 -\frac{1}{1+z_{\mathcal D}}\frac{dz_{\mathcal D}}{dt}
 =H_{\mathcal D}-\frac{d\ln\hat k^0}{dt}.
 \label{eq:CC_intermediate}
\end{equation}
Writing $d\ln\hat k^0/dt=a_{\mathcal D}H_{\mathcal D}\,d\ln\hat k^0/da_{\mathcal D}$
and using Equations~(\ref{eq:khat}) and (\ref{eq:ks}),
\begin{equation}
 -\frac{1}{1+z_{\mathcal D}}\frac{dz_{\mathcal D}}{dt}
 =\underbrace{\left[1-\frac{(n+2)\,k_s\,r^2_{\mathcal D}\,a^{n+2}_{\mathcal D}}
 {2(1-\kappa_{\mathcal D}r^2_{\mathcal D})}\right]}_{\equiv\,\mathcal F(z_{\mathcal D})}
 H_{\mathcal D}(z_{\mathcal D}),
 \label{eq:CCcorrection}
\end{equation}
where $H_{\mathcal D}(z_{\mathcal D})\equiv H_{\mathcal D}[a_{\mathcal D}(z_{\mathcal D})]$,
with the mapping $a_{\mathcal D}(z_{\mathcal D})$ obtained by integrating
the null-geodesic system. At $n=-2$ the template curvature is constant,
so $\hat k^0=1$ and $\mathcal F=1$. More generally, to leading order in $k_s r_{\mathcal D}^2$, the
departure of $\mathcal F$ from unity is proportional to $k_s$ and
therefore depends on the curvature normalisation of the template. In prescription \Rpre, Equation~(\ref{eq:zR}) gives
directly $-(1+z)^{-1}dz/dt=H_{\mathcal D}$, i.e.\ $\mathcal F=1$
\citep{Koksbang:2021qqc}. The CC prediction entering the likelihood is
therefore
\begin{equation}
 H_{\rm obs,th}(z)=
 \begin{cases}\mathcal F(z)\,H_{\mathcal D}(z) & (\Lpre,\ \Cpre),\\
 H_{\mathcal D}(z) & (\Rpre).\end{cases}
 \label{eq:HTM}
\end{equation}

\subsubsection{Distance Measures and BAO Scales}\label{sec:distances_bao}
The distance observables in the template-metric framework require
particular care because the observed redshift is not related to the
effective scale factor by the FLRW identity $1+z=a^{-1}$. We therefore
construct the observables directly from the template metric and their
observational definitions rather than assuming FLRW-specific
redshift--distance relations.

\textit{Angular-diameter and luminosity distances.} In the template
prescriptions (\Lpre\ and \Cpre), the transverse part of the template
metric, Equation~(\ref{eq:template_metric}), for a source at fixed
radial coordinate is
$ds_{\perp}^{2}=L^{2}a_{\mathcal D}^{2}r_{\mathcal D}^{2}\,d\Omega^{2}$
with $L=c/H_{\mathcal D0}$, so that
\begin{equation}
 d_A^{\rm TM}(z_{\mathcal D})=\frac{c}{H_{\mathcal D0}}\,a_{\mathcal D}\,r_{\mathcal D}(z_{\mathcal D}).
 \label{eq:dATM}
\end{equation}
We define in all three prescriptions
$\tilde D_M\equiv d_A/a_{\mathcal D}$, which in the template
prescriptions equals $(c/H_{\mathcal D0})\,r_{\mathcal D}$. Etherington's
reciprocity relation~\citep{Etherington:1933} together with Equation~(\ref{eq:redshift}) then gives 
\begin{equation}
 d_L^{\rm TM}=(1+z_{\mathcal D})^{2}d_A^{\rm TM}
 =(1+z_{\mathcal D})\,\hat k^0\,\tilde D_M
 =(1+z_{\mathcal D})\,\frac{c\,\hat k^0}{H_{\mathcal D0}}\,r_{\mathcal D}(z_{\mathcal D}).
 \label{eq:dLTM}
\end{equation}
In the statistical-homogeneity prescription (\Rpre), $D_A$ is
obtained from Equation~(\ref{eq:rasanen38}). Since $1+z=1/a_{\mathcal D}$,
$\tilde D_M=(1+z)D_A$ coincides with the conventional transverse
comoving distance, and $d_L=(1+z)^2D_A=(1+z)\tilde D_M$.

In all three prescriptions, the theoretical distance modulus is
\begin{equation}
 \mu_{\rm th}=5\log_{10}\left[\frac{d_L(z_{\rm CMB})}{\mathrm{Mpc}}\right]+25 ,
 \label{eq:muTM}
\end{equation}
where $z_{\rm CMB}$ is the PantheonPlus redshift in the CMB rest
frame (Section~\ref{sec:SN_data}).

\textit{Angular BAO scale.} The late-time scaling model does not
specify the pre-recombination physics that sets the sound horizon, so we
treat $r_d$ as an effective comoving ruler. We assume that this
ruler is comoving with the domain scale factor, so that its proper
transverse size at emission is $a_{\mathcal D}r_d$; this is a modelling
assumption rather than a geometrical identity. The predicted angular
scale is then
\begin{equation}
 \theta_{\rm BAO}(z)=\frac{180}{\pi}\,\frac{a_{\mathcal D}r_d}{d_A(z)}
 =\frac{180}{\pi}\,\frac{r_d}{\tilde D_M(z)},
 \label{eq:thetaTM}
\end{equation}
which in the template prescriptions reads
$\theta_{\rm BAO}=(180/\pi)\,H_{\mathcal D0}r_d/(c\,r_{\mathcal D})$.
Angular BAO therefore constrains the combination
$\alpha_{\rm BAO}\equiv H_{\mathcal D0}r_d$, which we treat as a
phenomenological scale parameter rather than deriving $r_d$ from
early-Universe physics.

\textit{BAO distance scales.}
For comparison with compressed BAO measurements, we interpret the
transverse and radial BAO information operationally in terms of the
angular and redshift extents of the acoustic ruler. Given the comoving
ruler $r_d$, we define
\begin{equation}
D_{\perp}\equiv\frac{r_d}{\theta_{\rm BAO}},
\qquad
D_{\parallel}\equiv\frac{r_d}{\Delta z_{\rm BAO}},
\label{eq:BAO_def}
\end{equation}
where $\theta_{\rm BAO}$ is expressed in radians. These definitions do
not presuppose that $D_\perp$ and $D_\parallel$ coincide with the FLRW
quantities $D_M$ and $D_H$.

With the transverse-ruler assumption introduced above,
Equation~(\ref{eq:thetaTM}) gives $D_\perp=\tilde D_M$ in all three
prescriptions. Explicitly,
\begin{equation}
D_{\perp}(z)=
\begin{cases}
\dfrac{c}{H_{\mathcal D0}}\,r_{\mathcal D}(z),
& (\Lpre,\ \Cpre),\\[2mm]
(1+z)D_A(z),
& (\Rpre).
\end{cases}
\label{eq:Dperp_prescriptions}
\end{equation}
For the template prescriptions this may equivalently be written as
$D_\perp=(1+z)d_A/\hat k^0$, and therefore differs from the
FLRW-like combination $(1+z)d_A$ whenever $\hat k^0\neq1$.

For the radial BAO scale, the template prescriptions require the local
mapping between radial coordinate and observed redshift. Using
Equation~(\ref{eq:rD}) and the chain rule gives
\begin{equation}
\left|\frac{dr_{\mathcal D}}{dz_{\mathcal D}}\right|
=
\frac{H_{\mathcal D0}}
{a_{\mathcal D}^{2}H_{\mathcal D}(a_{\mathcal D})
\left|dz_{\mathcal D}/da_{\mathcal D}\right|}
\sqrt{1-\kappa_{\mathcal D}(a_{\mathcal D})
r_{\mathcal D}^{2}(a_{\mathcal D})}.
\label{eq:dchidz_BAO}
\end{equation}
For a sufficiently narrow BAO feature, we identify its radial comoving
extent locally with the corresponding radial-coordinate interval,
so that
\begin{equation}
r_d=\frac{c}{H_{\mathcal D0}}
\left|\frac{dr_{\mathcal D}}{dz_{\mathcal D}}\right|
\Delta z_{\rm BAO}.
\label{eq:radial_ruler_TM}
\end{equation}
Combining Equations~(\ref{eq:BAO_def})--(\ref{eq:radial_ruler_TM})
therefore gives
\begin{equation}
D_{\parallel}^{\rm TM}(z_{\mathcal D})
=
\frac{c}
{a_{\mathcal D}^{2}H_{\mathcal D}(a_{\mathcal D})
\left|dz_{\mathcal D}/da_{\mathcal D}\right|}
\sqrt{1-\kappa_{\mathcal D}(a_{\mathcal D})
r_{\mathcal D}^{2}(a_{\mathcal D})},
\qquad (\Lpre,\ \Cpre).
\label{eq:DHTM}
\end{equation}
In the statistical-homogeneity prescription,
$1+z=a_{\mathcal D}^{-1}$, and hence
\begin{equation}
D_{\parallel}^{\Rpre}(z)
=\frac{c}{H_{\mathcal D}(z)}.
\label{eq:DHR}
\end{equation}

The BAO distance relations for the three prescriptions can therefore
be summarised as
\begin{equation}
\begin{aligned}
\Lpre,\ \Cpre:\qquad&
D_\perp=\frac{c}{H_{\mathcal D0}}\,r_{\mathcal D},
&
D_\parallel=
\frac{c\sqrt{1-\kappa_{\mathcal D}r_{\mathcal D}^{2}}}
{a_{\mathcal D}^{2}H_{\mathcal D}
|dz_{\mathcal D}/da_{\mathcal D}|},
\\[1mm]
\Rpre:\qquad&
D_\perp=(1+z)D_A,
\qquad
D_\parallel=\frac{c}{H_{\mathcal D}} .
\end{aligned}
\label{eq:BAO_prescriptions}
\end{equation}

Thus, in the template prescriptions the transverse BAO scale depends
on the curvature evolution through the integrated null-geodesic
solution $r_{\mathcal D}(z)$, whereas the radial scale also contains
the local curvature factor
$\sqrt{1-\kappa_{\mathcal D}r_{\mathcal D}^{2}}$ and the differential
redshift mapping $dz_{\mathcal D}/da_{\mathcal D}$. In \Rpre, the
corresponding quantities are obtained directly from $D_A(z)$ and
$H_{\mathcal D}(z)$. As a consistency check, in the flat-FLRW limit
$1+z=a_{\mathcal D}^{-1}$ and $\kappa_{\mathcal D}\rightarrow0$,
Equation~(\ref{eq:DHTM}) reduces to $D_\parallel=c/H(z)$.
%--------------------------------------
\section{Observational Data and Likelihood}\label{sec3}

We constrain the scaling backreaction model, parametrised by
$(n,\Omega^{\mathcal D}_{m0},H_{\mathcal D0})$ and evaluated under each
of the three light-propagation prescriptions, using cosmic chronometers
(CC), PantheonPlus Type~Ia supernovae (SNe~Ia), and angular BAO
measurements. \ifDESI DESI DR2 BAO measurements are used only as a
separate consistency test (Section~\ref{sec:BAO_data}) and are not
combined with these data. \fi
We compare the resulting constraints with flat and non-flat
$\Lambda$CDM using the same datasets and, wherever applicable, the same
likelihood implementation. The uniform prior ranges are listed in
Table~\ref{tab:priors}, and posteriors are sampled with the
affine-invariant ensemble sampler \texttt{emcee}
\citep{Foreman_Mackey_2013}.

%-------------------------------------------------------------
\subsection{Cosmic Chronometers}\label{sec:CC_data}

We use $N_{\rm CC}=30$ cosmic-chronometer (CC) measurements spanning
$0.07\leq z\leq1.965$, following the compilation summarised by
\citet{Moresco:2022phi}.
The CC observable is the differential redshift--time quantity of
Section~\ref{sec:cc_theory}, so the theoretical prediction is
$H_{\rm obs,th}$ of Equation~(\ref{eq:HTM}), which differs from
$H_{\mathcal D}$ in the two template prescriptions. We use the quoted
uncertainty of each measurement and a diagonal covariance, and
therefore do not include the correlated stellar-population-synthesis
systematics of \citet{Moresco:2020fbm}. These correlate measurements
at different redshifts, and neglecting them may yield tighter CC
constraints than an analysis with the full systematic covariance; we
return to this limitation in Section~\ref{sec5}. The CC log-likelihood is
\begin{equation}
\ln\mathcal L_{\rm CC}
=
-\frac12\sum_{i=1}^{N_{\rm CC}}
\frac{\left[H_{{\rm CC},i}-H_{\rm obs,th}(z_i)\right]^2}
{\sigma_{H,i}^{2}}.
\label{eq:CC_like}
\end{equation}

\begin{table}[t]
\centering
\caption{Uniform prior ranges adopted for the free parameters.
Parameters not relevant to a given model or dataset are omitted from
that fit. The BAO scale parameter $\alpha_{\rm BAO}\equiv H_0r_d$ is
sampled directly in analyses containing BAO data; when CC data are
included, so that $H_0$ is constrained, $r_d=\alpha_{\rm BAO}/H_0$ is
reported as a derived quantity. For the scaling model, $H_0$ and
$\Omega_{m0}$ in this and the following tables correspond to
$H_{\mathcal D0}$ and $\Omega^{\mathcal D}_{m0}$, respectively.}
\label{tab:priors}
\renewcommand{\arraystretch}{1.3}
\setlength{\tabcolsep}{6pt}
\begin{tabular}{lcc}
\hline\hline
Parameter & Symbol & Prior range \\
\hline
Matter density & $\Omega_{m0}$ & $(0.01,\;0.99)$ \\
Spatial curvature [non-flat $\Lambda$CDM] & $\Omega_{k0}$ & $(-0.60,\;0.60)$ \\
Scaling index [Scaling] & $n$ & $(-3.0,\;3.0)$ \\
Hubble constant & $H_0\,[\mathrm{km\,s^{-1}\,Mpc^{-1}}]$ & $(40,\;100)$ \\
BAO scale combination & $\alpha_{\rm BAO}\,[\mathrm{km\,s^{-1}}]$ & $(4000,\;20000)$ \\
Stretch coefficient & $\alpha_{\rm SN}$ & $(0,\;1)$ \\
Colour coefficient & $\beta$ & $(0,\;10)$ \\
Mass-step amplitude & $\Delta M$ & $(-0.2,\;0.2)$ \\
Fiducial absolute magnitude & $M_B$ & $(-22,\;-17)$ \\
\hline
\end{tabular}
\end{table}

%-------------------------------------------------------------
\subsection{Type Ia Supernovae: PantheonPlus}\label{sec:SN_data}

We use the PantheonPlus compilation
\citep{Scolnic:2021amr,Brout:2022vxf}. Rather than the released
standardised distance moduli, we use the light-curve quantities and
sample the standardisation nuisance parameters jointly with the
cosmological parameters. The observed distance modulus is
\begin{equation}
\mu_{{\rm obs},i}
=m^*_{B,i}-M_B+\alpha_{\rm SN}x_{1,i}-\beta c_i
-\delta\mu_{{\rm bias},i}-\Delta M_i ,
\label{eq:Tripp}
\end{equation}
where
$\Delta M_i=\Delta M[\tfrac12-\Theta(\log_{10}M_{\star,i}/M_\odot-10)]$
and $\delta\mu_{{\rm bias},i}$ is the bias correction supplied by the
PantheonPlus analysis.

For the cosmological redshift we adopt the CMB-frame redshift
$z_{\rm CMB}$ rather than the Hubble-diagram redshift $z_{\rm HD}$.
The latter incorporates peculiar-velocity corrections obtained from
a reconstruction of the local density and velocity fields
\citep{Carr:2021lcj,Peterson:2021hel}. While these corrections are appropriate
for conventional Hubble-diagram analyses, their interpretation is less
direct for the models considered here, because the relation between
the volume scale factor and the observed redshift is itself part of
the light-propagation prescription. In particular, the template
prescriptions predict
$1+z_{\mathcal D}=\hat{k}^{0}/a_{\mathcal D}$ rather than the FLRW
relation $1+z=a^{-1}$. We therefore use $z_{\rm CMB}$ in the baseline
analysis to avoid applying a reconstructed peculiar-velocity
correction before testing the alternative redshift mappings considered
here. The impact of this choice is assessed explicitly by repeating
the analysis with $z_{\rm HD}$ in Section~\ref{sec4}.

Using $z_{\rm CMB}$ leaves residual peculiar-velocity effects that are
partially corrected in $z_{\rm HD}$. To reduce their importance, we
restrict the sample to $z_{\rm CMB}>0.033$. At this redshift, the
usual low-redshift estimate for a line-of-sight peculiar velocity of
$250\,{\rm km\,s^{-1}}$ corresponds to approximately a $0.055$ mag
perturbation in distance modulus, with the effect decreasing toward
higher redshift. This cut leaves $N_{\rm SN}=1175$ supernovae.

The likelihood uses the statistical plus systematic covariance,
\begin{equation}
\ln\mathcal L_{\rm SN}
=-\frac12\,\delta\boldsymbol{\mu}^{\rm T}
(C^{\rm SN})^{-1}\delta\boldsymbol{\mu}
+\mathrm{const},
\qquad
\delta\mu_i=\mu_{{\rm obs},i}-\mu_{\rm th}(z_i).
\label{eq:SN_like}
\end{equation}
Here $\mu_{\rm th}$ follows from the model-specific luminosity
distance. This treatment is an approximate re-analysis of the released
PantheonPlus light-curve products: the supplied bias corrections and
systematic covariance were constructed within the PantheonPlus
analysis pipeline, including its adopted redshift and peculiar-velocity
treatment, and are not recomputed here when
$(\alpha_{\rm SN},\beta,\Delta M)$ vary or when $z_{\rm CMB}$ is used
in place of $z_{\rm HD}$. We also neglect the heliocentric factor
$(1+z_{\rm hel})/(1+z_{\rm CMB})$ in the luminosity distance; its
numerical impact for the adopted sample is small.
%-------------------------------------------------------------
\subsection{Angular Baryon Acoustic Oscillations}\label{sec:thetaBAO_data}

We use $N_{\theta{\rm BAO}}=10$ angular BAO measurements spanning
$0.110\leq z\leq2.225$ (Table~\ref{tab:thetaBAO}), based on the
compilation of \citet{Kumar:2026kbo} and including measurements from
SDSS DR7, DR11, DR12, BOSS DR12Q and DES Y6
\citep{Alcaniz:2016ryy,Carvalho:2017tuu,deCarvalho:2021azj,deCarvalho:2017xye,DES:2024pwq}.
Earlier overlapping SDSS DR10 measurements are excluded to avoid
duplication. We sample the ruler combination
$\alpha_{\rm BAO}\equiv H_{\mathcal D0}r_d$ over the range in
Table~\ref{tab:priors}. In the absence of a published covariance for
this heterogeneous compilation, we adopt a diagonal Gaussian likelihood,
\begin{equation}
\ln\mathcal L_{\theta{\rm BAO}}
=-\frac12\sum_{i=1}^{N_{\theta{\rm BAO}}}
\frac{\left[\theta_{{\rm BAO,data},i}-\theta_{{\rm BAO,th}}(z_i)\right]^2}{\sigma_{\theta,i}^{2}},
\label{eq:thetaBAO_like}
\end{equation}
which neglects possible correlations between measurements, most
notably among the closely spaced SDSS DR11 redshift shells. Angular BAO
measured in narrow redshift shells avoids the fiducial
three-dimensional distance conversion of standard anisotropic BAO
analyses, but residual dependence can enter through the shell
construction, projection effects and fitting procedure; we therefore
regard these data as having reduced, rather than vanishing,
fiducial-cosmology dependence.
The ruler combination $\alpha_{\rm BAO}=H_{\mathcal D0}r_d$ is treated as
a free parameter, independent of $\Omega^{\mathcal D}_{m0}$, rather than
computed from early-Universe physics: the late-time domain-averaged
matter density entering the Buchert equations has no established
mapping to the physical densities that determine the sound horizon.
The derived $r_d=\alpha_{\rm BAO}/H_{\mathcal D0}$ should therefore be
interpreted as an effective BAO calibration rather than as a prediction
of the pre-recombination sound horizon.
\begin{table}[t]
\centering
\caption{Angular BAO measurements used in this work.}
\label{tab:thetaBAO}
\renewcommand{\arraystretch}{1.2}
\setlength{\tabcolsep}{6pt}
\begin{tabular}{cccl}
\hline\hline
$z$ & $\theta_{\rm BAO}$ [deg] & $\sigma_\theta$ [deg] & Survey / Reference \\
\hline
0.110 & 19.800 & 3.260 & SDSS DR12 \citep{deCarvalho:2021azj} \\
0.235 & 9.060 & 0.230 & SDSS DR7 \citep{Alcaniz:2016ryy} \\
0.365 & 6.330 & 0.220 & SDSS DR7 \citep{Alcaniz:2016ryy} \\
0.570 & 4.590 & 0.360 & SDSS DR11 \citep{Carvalho:2017tuu} \\
0.590 & 4.390 & 0.330 & SDSS DR11 \citep{Carvalho:2017tuu} \\
0.610 & 3.850 & 0.310 & SDSS DR11 \citep{Carvalho:2017tuu} \\
0.630 & 3.900 & 0.430 & SDSS DR11 \citep{Carvalho:2017tuu} \\
0.650 & 3.550 & 0.160 & SDSS DR11 \citep{Carvalho:2017tuu} \\
0.850 & 2.937 & 0.062 & DES Y6 \citep{DES:2024pwq} \\
2.225 & 1.770 & 0.310 & BOSS DR12Q \citep{deCarvalho:2017xye} \\
\hline
\end{tabular}
\end{table}

\ifDESI
%-------------------------------------------------------------
\subsection{DESI DR2 BAO: Consistency Test}\label{sec:BAO_data}

We use the DESI DR2 BAO measurements \citep{DESI:2025zgx} in seven
effective-redshift bins over $0.295\leq z_{\rm eff}\leq2.33$. Six bins
provide correlated measurements of $D_M/r_d$ and $D_H/r_d$, while the
lowest-redshift BGS bin provides the isotropic combination
\begin{equation}
    D_V(z)\equiv\left[z\,D_H(z)D_M^2(z)\right]^{1/3},
    \label{eq:DV}
\end{equation}
giving $N_{\rm data}=13$. We use the published measurements and
per-bin covariance matrices without modification. The standard FLRW
expressions for $D_M$, $D_H$ and $D_V$ do not directly carry over to the
template geometry, so the model quantities compared with the reported
$D_M/r_d$ and $D_H/r_d$ are $D_\perp/r_d$ and $D_\parallel/r_d$ of
Section~\ref{sec:distances_bao}, i.e.\
$[(c/H_{\mathcal D0})r_{\mathcal D},\,D_\parallel^{\rm TM}]$ in \Lpre\ and
\Cpre, and $[(1+z)D_A,\,c/H_{\mathcal D}]$ in \Rpre. The isotropic model
quantity is
\begin{equation}
    D_{V,\rm BAO}\equiv\left[z\,D_\parallel\,D_\perp^{2}\right]^{1/3}.
    \label{eq:DVTM}
\end{equation}
For each anisotropic DESI bin, we define
\begin{equation}
    \mathbf{X}_{i,\rm obs}
    =
    \left(
    \frac{D_M(z_i)}{r_d},
    \frac{D_H(z_i)}{r_d}
    \right),
\end{equation}
while for the scaling model
\begin{equation}
    \mathbf{X}_{i,\rm th}
    =\left(\frac{D_{\perp}(z_i)}{r_d},\frac{D_{\parallel}(z_i)}{r_d}\right).
    \label{eq:BAO_vec}
\end{equation}
The likelihood is
\begin{equation}
    \ln\mathcal{L}_{\rm DESI}
    =
    -\frac12
    \sum_i
    \boldsymbol{\delta}_i^\top
    C_i^{-1}
    \boldsymbol{\delta}_i
    -\frac12
    \frac{
    \left[
    (D_{V,\rm BAO}/r_d)_{\rm th}
    -(D_V/r_d)_{\rm obs}
    \right]^2}
    {\sigma^2_{D_V/r_d}},
    \label{eq:BAO_like}
\end{equation}
where
$\boldsymbol{\delta}_i=
\mathbf{X}_{i,\rm th}-\mathbf{X}_{i,\rm obs}$.
The interpretation of DESI compressed distances requires additional
caveats for the scaling model. The published $D_M/r_d$ and $D_H/r_d$
values are extracted after converting observed angles and redshifts
into separations using a fiducial FLRW cosmology and fitting dilation
parameters to the BAO signal. Although this procedure is robust
against changes of fiducial cosmology within the FLRW framework, its
equivalence to the template-metric scales $D_\perp$ and
$D_\parallel^{\rm TM}$ of Equations~(\ref{eq:BAO_def}) and
(\ref{eq:DHTM}) has not been established.
The DESI constraints on the scaling model should therefore be
interpreted as conditional on the standard compressed-BAO framework
and, for the radial sector, on the coordinate-ruler prescription
introduced in Section~\ref{sec:distances_bao}. 
For these reasons, and because the published values are compressed
within a fiducial FLRW analysis, we treat DESI as a separate consistency
test and do not include it in the principal
CC+PantheonPlus+$\theta_{\rm BAO}$ combination.
%We treat $\alpha_{\rm BAO}=H_0r_d$ independently of $\Omega_{m0}$.
\fi
%-------------------------------------------------------------
\subsection{Model Comparison and Dataset Consistency}\label{sec:model_comparison}

For each model we report the minimum $\chi^2$ together with the Akaike
and Bayesian information criteria,
\begin{equation}
{\rm AIC}=\chi^2_{\min}+2k,
\qquad
{\rm BIC}=\chi^2_{\min}+k\ln N,
\label{eq:AICBIC}
\end{equation}
where $k$ is the number of fitted parameters, including nuisance
parameters, and $N$ the number of data points. The minimum $\chi^2$ is
obtained by Nelder--Mead optimisation initialised from high-likelihood
posterior samples, rather than from the best retained MCMC sample.
$\Delta{\rm AIC}$ and $\Delta{\rm BIC}$ are quoted relative to flat
$\Lambda$CDM and are used as approximate complexity-penalised
diagnostics. For reference, we also report the large-sample
approximation $\ln B_{\rm BIC}\simeq-\Delta{\rm BIC}/2$
\citep{Kass:1995loi}, rather than a directly computed Bayesian
evidence, and interpret $|\ln B_{\rm BIC}|<1$, $1$--$2.5$, $2.5$--$5$
and $\geq5$ as inconclusive, weak, moderate and strong,
respectively \citep{Jeffreys:1961, Trotta:2008qt}.

In prescription \Rpre, $n=0$ reproduces the flat-$\Lambda$CDM background
observables, so we also quote the nested-model likelihood-ratio
statistic $\Delta\chi^2_{n=0}\equiv\chi^2_{\min}(\Lambda{\rm CDM})-\chi^2_{\min}$.
Distances of $n$ from reference values quoted in units of $\sigma$ are
Gaussian-equivalent and are based on the marginalised posterior.

The mutual consistency of the datasets is quantified by
\begin{equation}
\Delta\chi^2_{\rm cons}\equiv\chi^2_{\min}({\rm joint})-\sum_i\chi^2_{\min}(i),
\label{eq:chi2_cons}
\end{equation}
which for approximately Gaussian likelihoods follows a $\chi^2$
distribution with $\nu=\sum_i k_i-k_{\rm joint}$ degrees of freedom; we
quote the corresponding Gaussian-equivalent significance, which should
be regarded as approximate. Posterior summaries are computed from
equally weighted MCMC samples, and derived quantities are evaluated
sample by sample, in particular $r_d=\alpha_{\rm BAO}/H_{\mathcal D0}$.
%---------------------------------------------------
\section{Results}\label{sec4}
%---------------------------------------------------
All models and prescriptions are analysed with the same data,
likelihoods and priors. Flat and non-flat $\Lambda$CDM are common to
all comparisons, so that differences between the three Scaling entries
isolate the effect of the light-propagation prescription. Our principal
results are those from CC+PantheonPlus+$\theta_{\rm BAO}$
(Sections~\ref{sec:res_individual}--\ref{sec:res_modelsel})\ifDESI; DESI
DR2 is analysed separately as a consistency test
(Section~\ref{sec:res_DESI})\fi. Model comparison statistics are quoted
relative to flat $\Lambda$CDM.

%%%%%%%%%%%%%%%%%%%%%%%%%%%%%%%%%%%%%%%%%%%%%%%%%%%%%%%%%%%%%%%%
\subsection{Individual Probes}\label{sec:res_individual}

Table~\ref{tab:res_individual} summarises the constraints obtained from
each probe separately. These single-probe fits are useful for identifying
which observables constrain the Scaling parameters and how those
constraints depend on the light-propagation prescription.

\textit{Cosmic chronometers.}
Flat $\Lambda$CDM gives
$\Omega_{m0}=\val{0.333\pm0.061}$ and
$H_0=\val{67.7\pm3.1}$\,km\,s$^{-1}$\,Mpc$^{-1}$,
consistent with previous chronometer-only analyses
\citep{Moresco:2016mzx,Moresco:2022phi}.
For the scaling model, CC alone provides only a weak constraint on the
scaling index. The two template prescriptions give
$n=\val{-0.49\pm1.01}$ (\Lpre) and
$n=\val{-0.66\pm0.87}$ (\Cpre), whereas the
statistical-homogeneity prescription gives
$n=\val{+0.57\pm1.54}$ (\Rpre), with a posterior width close to the
standard deviation of the uniform prior,
$6/\sqrt{12}\simeq1.73$.
The broader and shifted constraint in \Rpre\ reflects the different
mapping between the averaged expansion and the CC observable:
prescriptions \Lpre\ and \Cpre\ constrain
$\mathcal{F}(z)H_{\mathcal D}(z)$, evaluated through the redshift
relation $1+z=\hat k^0/a_{\mathcal D}$, whereas \Rpre\ constrains
$H_{\mathcal D}(z)$ directly [Equation~(\ref{eq:HTM})].
Given the large uncertainties, however, the sign of the CC-only
posterior mean should not be overinterpreted. None of the extended
models yields a meaningful improvement in the minimum $\chi^2$ relative
to flat $\Lambda$CDM; in \Lpre\ and \Cpre, which do not contain flat
$\Lambda$CDM as a special case, $\chi^2_{\min}$ is in fact slightly
higher, by $\val{0.52}$ and $\val{0.45}$, respectively. With $N=30$,
the additional parameter incurs a BIC penalty $\ln N\simeq3.4$, giving
$\Delta{\rm BIC}\simeq\val{+3.3}$--$\val{+3.9}$.

\textit{PantheonPlus.}
Flat $\Lambda$CDM gives
$\Omega_{m0}=\val{0.342\pm0.021}$, close to
$0.334\pm0.018$ obtained by \citet{Brout:2022vxf} using
$z_{\rm HD}$; applying our likelihood with $z_{\rm HD}$ gives
$\val{0.332\pm0.020}$. The Hubble constant remains prior dominated
because of the supernova absolute-magnitude degeneracy.
The Scaling constraints are
$n=\val{-0.65\pm0.31}$ (\Lpre),
$\val{-0.61\pm0.34}$ (\Cpre), and
$\val{-0.33\pm0.41}$ (\Rpre).
The close agreement between \Lpre\ and \Cpre\ indicates that, for
supernovae alone, changing the curvature normalisation within the
template-metric framework has a relatively small effect compared with
changing to the statistical-homogeneity prescription.
The displacement of the \Rpre\ constraint toward $n=0$ reflects the
different redshift--distance mapping. In the template prescriptions,
$d_L^{\rm TM}=(1+z)\hat{k}^0\tilde D_M$
[Equation~(\ref{eq:dLTM})], with
$1+z=\hat k^0/a_{\mathcal D}$ and $\tilde D_M$ determined by null
propagation through the evolving template geometry, whereas in \Rpre\
$d_L=(1+z)\tilde D_M$ with $1+z=1/a_{\mathcal D}$.
The resulting difference therefore reflects the combined redshift and
distance mapping rather than the explicit $\hat k^0$ factor alone.

All three Scaling prescriptions improve the best-fit $\chi^2$ only
slightly relative to flat $\Lambda$CDM,
$\Delta\chi^2\simeq\val{-0.8}$ to $\val{-1.0}$.
This improvement is insufficient to compensate for the additional
parameter, giving
$\Delta{\rm BIC}\simeq\val{+6.1}$--$\val{+6.3}$, similar to the
non-flat $\Lambda$CDM case.
As a check on the redshift convention, our baseline $z_{\rm CMB}$ shifts the
SN-only Scaling constraint relative to a $z_{\rm HD}$ analysis by
$\Delta n\simeq\val{-0.18}$ (\Lpre),
$\val{-0.17}$ (\Cpre), and
$\val{-0.21}$ (\Rpre), corresponding to approximately half of the
individual-probe uncertainty. The flat-$\Lambda$CDM matter density
increases by approximately $\val{0.01}$, whereas
$\Omega^{\mathcal D}_{m0}$ in the Scaling fits decreases by a similar
amount. These comparisons are not shown in the figures; the two
redshift cuts also differ by one supernova.

\textit{Angular BAO.}
The ten $\theta_{\rm BAO}$ measurements alone constrain the scaling
index only weakly. The posterior means,
$n=\val{+0.04}$ (\Lpre), $\val{+0.14}$ (\Cpre), and
$\val{+0.22}$ (\Rpre), have uncertainties of order
$\val{1.5}$--$\val{1.7}$ and should not be interpreted as preferred
values: the posterior tails extend to the adopted prior boundaries
$n=\pm3$. The inferred BAO scale,
$\alpha_{\rm BAO}=H_{\mathcal D0}r_d$, is much more stable,
remaining near $1.06\times10^4$\,km\,s$^{-1}$ across all models.
The minimum $\chi^2$ values are likewise very similar, with
$|\Delta\chi^2|<0.3$ relative to flat $\Lambda$CDM. Consequently, the
additional parameter is not supported by this dataset alone, yielding
$\Delta{\rm BIC}\simeq\val{+2.0}$--$\val{+2.3}$.
The posterior mean of the matter fraction also differs between the
prescriptions,
$\Omega^{\mathcal D}_{m0}=\val{0.44}$ and $\val{0.41}$ in \Lpre\ and
\Cpre, compared with $\val{0.27}$ in \Rpre, although these values
should be interpreted cautiously because of the broad, prior-limited
$n$ posterior.

More generally, when used alone, CC constrains $n$ only broadly and
$\theta_{\rm BAO}$ is strongly prior limited, whereas PantheonPlus
already constrains $n$ at the level
$\sigma_n\simeq\val{0.31}$--$\val{0.41}$. Combining the probes reduces
this uncertainty to $\sigma_n\simeq\val{0.26}$--$\val{0.35}$, an improvement of approximately $\val{14}$--$\val{19}\%$ depending on the
prescription. The probes are complementary: the supernovae primarily
constrain the shape of the distance--redshift relation, CC supplies an
absolute expansion-rate scale, and angular BAO constrains
$\alpha_{\rm BAO}=H_{\mathcal D0}r_d$. Their combination therefore
tightens the Scaling constraints while simultaneously determining the
late-time expansion and BAO scale parameters.
%%%%%%%%%%%%%%%%%%%%%%%%%%%%%%%%%%%%%%%%%%
\begin{table*}
\centering
\caption{Constraints from individual probes (posterior means and 68\%
intervals). $\Delta\chi^2$, $\Delta$AIC and $\Delta$BIC are relative to
flat $\Lambda$CDM. For CC and $\theta_{\rm BAO}$ the posterior of $n$ is
limited by the prior $(-3,3)$.
}
\label{tab:res_individual}
\renewcommand{\arraystretch}{1.25}
\setlength{\tabcolsep}{3.5pt}
\begin{tabular}{llccccccc}
\hline\hline
Data & Model & $\Omega_{m0}$ & $n$ or $\Omega_{k0}$ & $H_0$ or $\alpha_{\rm BAO}$ & $\chi^2_{\min}$ & $\Delta\chi^2$ & $\Delta$AIC & $\Delta$BIC \\
\hline
 CC & flat $\Lambda$CDM & $0.333\pm0.061$ & $-$ & $67.7\pm3.1$ & $14.50$ & 0 & 0 & 0 \\
 $N=30$ & non-flat $\Lambda$CDM & $0.337\pm0.129$ & $-0.01\pm0.38$ & $67.9\pm3.9$ & $14.46$ & $-0.04$ & $+1.96$ & $+3.36$ \\
  & Scaling \Lpre & $0.330\pm0.084$ & $-0.49\pm1.01$ & $67.2\pm5.3$ & $15.02$ & $+0.52$ & $+2.52$ & $+3.93$ \\
  & Scaling \Cpre & $0.328\pm0.085$ & $-0.66\pm0.87$ & $66.1\pm4.5$ & $14.95$ & $+0.45$ & $+2.45$ & $+3.85$ \\
  & Scaling \Rpre & $0.304^{+0.070}_{-0.062}$ & $+0.57\pm1.54$ & $70.0\pm6.2$ & $14.36$ & $-0.14$ & $+1.86$ & $+3.26$ \\
\hline
 PantheonPlus & flat $\Lambda$CDM & $0.342\pm0.021$ & $-$ & prior dom. & $1051.09$ & 0 & 0 & 0 \\
 $N=1175$ & non-flat $\Lambda$CDM & $0.294\pm0.056$ & $+0.13\pm0.14$ & $''$ & $1050.27$ & $-0.82$ & $+1.18$ & $+6.25$ \\
  & Scaling \Lpre & $0.385\pm0.048$ & $-0.65\pm0.31$ & $''$ & $1050.28$ & $-0.81$ & $+1.19$ & $+6.26$ \\
  & Scaling \Cpre & $0.369\pm0.051$ & $-0.61\pm0.34$ & $''$ & $1050.09$ & $-1.00$ & $+1.00$ & $+6.07$ \\
  & Scaling \Rpre & $0.307\pm0.047$ & $-0.33\pm0.41$ & $''$ & $1050.11$ & $-0.98$ & $+1.02$ & $+6.09$ \\
\hline
 $\theta_{\rm BAO}$ & flat $\Lambda$CDM & $0.289\pm0.083$ & $-$ & $10694\pm362$ & $6.00$ & 0 & 0 & 0 \\
 $N=10$ & non-flat $\Lambda$CDM & $0.285\pm0.122$ & $+0.01\pm0.39$ & $10698\pm425$ & $5.98$ & $-0.02$ & $+1.98$ & $+2.28$ \\
  & Scaling \Lpre & $0.438\pm0.122$ & $+0.04\pm1.52$ & $10538\pm518$ & $5.72$ & $-0.28$ & $+1.72$ & $+2.03$ \\
  & Scaling \Cpre & $0.405\pm0.117$ & $+0.14\pm1.55$ & $10606\pm512$ & $5.76$ & $-0.23$ & $+1.77$ & $+2.07$ \\
  & Scaling \Rpre & $0.272\pm0.111$ & $+0.22\pm1.65$ & $10707\pm572$ & $5.98$ & $-0.02$ & $+1.98$ & $+2.29$ \\
\hline
\end{tabular}
\end{table*}
%%%%%%%%%%%%%%%%%%%%%%%%%%%%%%%%%%%%%%%%%%%%%%%%%%%%%%%
\subsection{Joint Constraints from CC, PantheonPlus and Angular BAO}
\label{sec:res_joint}

\begin{figure}[t]
\centering
\includegraphics[width=18cm]{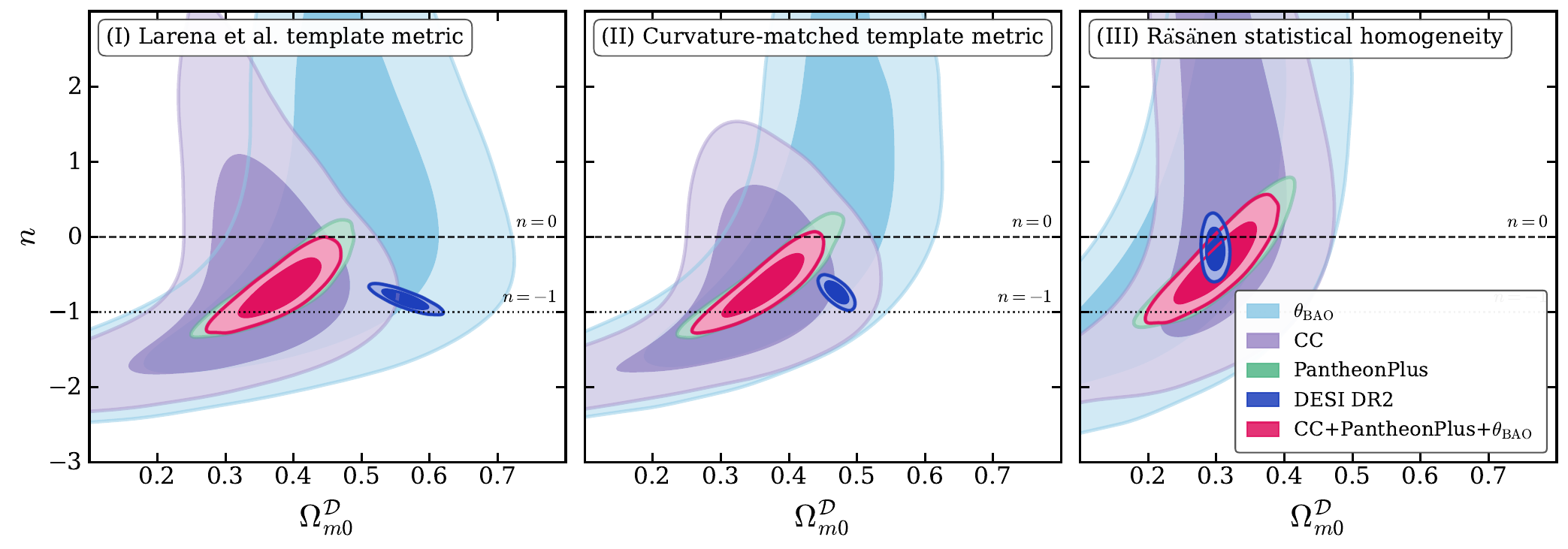}
\caption{Marginalised $68\%$ and $95\%$ contours in the
$(\Omega^{\mathcal D}_{m0},n)$ plane for prescriptions \Lpre\
(Larena et al.), \Cpre\ (curvature-matched) and \Rpre\
(R\"as\"anen), from $\theta_{\rm BAO}$, CC, PantheonPlus and DESI
DR2 separately and from the joint CC+PantheonPlus+$\theta_{\rm BAO}$
analysis; DESI is shown for comparison only and is not included in the
joint fit. The dataset legend is shown in the right panel.
Horizontal lines mark $n=0$ and $n=-1$.}
\label{fig:contour_presc}
\end{figure}

Table~\ref{tab:res_joint} and Figure~\ref{fig:contour_presc} present
the principal joint constraints. For flat $\Lambda$CDM, the combination
gives
$\Omega_{m0}=\val{0.336\pm0.019}$ and
$H_0=\val{67.4\pm1.7}$\,km\,s$^{-1}$\,Mpc$^{-1}$.

\textit{Template prescriptions.}
Prescription \Lpre\ gives
$n=\val{-0.68\pm0.26}$ and
$\Omega^{\mathcal D}_{m0}=\val{0.383\pm0.039}$.
Correcting the curvature normalisation (\Cpre) produces only a modest
shift, to
$n=\val{-0.65\pm0.27}$ and
$\Omega^{\mathcal D}_{m0}=\val{0.366\pm0.039}$,
while lowering $\chi^2_{\min}$ by $0.45$.
%The close agreement of the two constraints shows that the curvature normalisation has a relatively small effect within the template-metric framework. 
In both prescriptions the scaling index lies between
$n=0$ and $n=-1$: the constraints are
$\val{2.4}$--$\val{2.6}\sigma$ from $n=0$ and
$\val{1.2}$--$\val{1.3}\sigma$ from the perturbative value $n=-1$.

\textit{Statistical-homogeneity prescription.}
Prescription \Rpre\ gives
\begin{equation}
n=\val{-0.36\pm0.35},\qquad
\Omega^{\mathcal D}_{m0}=\val{0.302\pm0.039},\qquad
H_{\mathcal D0}=\val{67.1\pm1.7}\ 
{\rm km\,s^{-1}\,Mpc^{-1}},
\label{eq:joint_results}
\end{equation}
placing the posterior mean $\val{1.0}\sigma$ from $n=0$ and
$\val{1.8}\sigma$ from the perturbative value $n=-1$.
For this prescription, flat $\Lambda$CDM is nested within
the scaling model at $n=0$, and the corresponding
likelihood-ratio statistic is
$\Delta\chi^2_{n=0}=1.13$.

The comparison between prescriptions is particularly informative.
The averaged dynamics and datasets are identical, yet changing the
light-propagation prescription shifts the inferred scaling index from
$n\simeq-0.65$--$-0.68$ in the two template constructions to
$n\simeq-0.36$ in the statistical-homogeneity construction. The
corresponding matter fraction shifts from
$\Omega^{\mathcal D}_{m0}\simeq0.37$--$0.38$ to
$\simeq0.30$. By contrast, modifying the curvature normalisation from
\Lpre\ to \Cpre\ produces only a small displacement of the joint
posterior. This hierarchy is also apparent in
Figure~\ref{fig:contour_presc}: the joint contours for the two template
prescriptions occupy similar regions of the
$(\Omega^{\mathcal D}_{m0},n)$ plane, whereas the \Rpre\ contour is
shifted toward $n=0$.

The negative scaling index inferred with the template prescriptions
is therefore not determined by the averaged expansion history alone.
Rather, it depends on how that expansion history is mapped to observed
redshifts and distances along the light cone. In \Lpre\ and \Cpre\
this mapping involves the template-metric redshift relation
$1+z=\hat{k}^0/a_{\mathcal D}$ and the corresponding null-geodesic
distance, together with the chronometer factor $\mathcal F(z)$,
whereas \Rpre\ employs the statistical-homogeneity mapping
$1+z=1/a_{\mathcal D}$ and directly relates the chronometers to
$H_{\mathcal D}$. The PantheonPlus-only results of
Section~\ref{sec:res_individual} already show the same qualitative
prescription dependence, while the effect of the chronometer
correction is examined separately in Appendix~\ref{app:Fz_robustness}.

Despite these shifts in the inferred parameters, the three probes are
mutually consistent within each prescription, with
$\Delta\chi^2_{\rm cons}\le\val{0.8}$
(Table~\ref{tab:res_joint}).

\begin{table*}
\centering
\caption{Joint CC+PantheonPlus+$\theta_{\rm BAO}$ constraints
($N_{\rm data}=1215$). $r_d=\alpha_{\rm BAO}/H_0$ is derived sample by
sample (Table~\ref{tab:priors}). $q_0$, $z_{\rm tr}$ and $z_{\rm mX}$
(matter--dark-sector equality) are evaluated at the posterior mean; for the scaling model
$z_{\rm tr}$ and $z_{\rm mX}$ use the prescription-specific redshift
mapping. $\Delta\chi^2_{\rm cons}$ is the dataset-consistency statistic of
Equation~(\ref{eq:chi2_cons}) with $\nu$ degrees of freedom; all values
correspond to $\le\val{0.2}\sigma$.} 

\label{tab:res_joint}
\renewcommand{\arraystretch}{1.25}
\setlength{\tabcolsep}{4pt}
\begin{tabular}{lccccc}
\hline\hline
 & Flat $\Lambda$CDM & Non-flat $\Lambda$CDM & Scaling \Lpre & Scaling \Cpre & Scaling \Rpre \\
\hline
$\Omega_{m0}$ & $\val{0.336\pm0.019}$ & $\val{0.284\pm0.053}$ & $\val{0.383\pm0.039}$ & $\val{0.366\pm0.039}$ & $\val{0.302\pm0.039}$ \\
$\Omega_{k0}$ & $-$ & $\val{0.142\pm0.137}$ & $-$ & $-$ & $-$ \\
$n$ & $-$ & $-$ & $\val{-0.682\pm0.260}$ & $\val{-0.646\pm0.274}$ & $\val{-0.356\pm0.354}$ \\
$w^{\mathcal D}_X$ & $-1$ & $-1$ & $\val{-0.773\pm0.087}$ & $\val{-0.785\pm0.091}$ & $\val{-0.881\pm0.118}$ \\
%\new{$\Omega^{\mathcal D}_{\mathcal R0}$} & $-$ & $-$ & $\val{0.82}$ & $\val{0.85}$ & $\val{0.99}$ \\
%\new{$\Omega^{\mathcal D}_{\mathcal Q0}$} & $-$ & $-$ & $\val{-0.20}$ & $\val{-0.22}$ & $\val{-0.29}$ \\
$H_0\,[{\rm km\,s^{-1}\,Mpc^{-1}}]$ & $\val{67.44\pm1.75}$ & $\val{66.85\pm1.88}$ & $\val{65.54\pm1.75}$ & $\val{65.91\pm1.69}$ & $\val{67.09\pm1.71}$ \\
$\alpha_{\rm BAO}\,[{\rm km\,s^{-1}}]$ & $\val{10490\pm156}$ & $\val{10450\pm156}$ & $\val{10560\pm165}$ & $\val{10548\pm165}$ & $\val{10447\pm163}$ \\
$r_d\,[{\rm Mpc}]$ & $\val{155.6\pm4.2}$ & $\val{156.4\pm4.4}$ & $\val{161.2\pm4.4}$ & $\val{160.1\pm4.4}$ & $\val{155.8\pm4.1}$ \\
$q_0$ & $\val{-0.50}$ & $\val{-0.43}$ & $\val{-0.22}$ & $\val{-0.25}$ & $\val{-0.42}$ \\
$z_{\rm tr}$ & $\val{0.58}$ & $\val{0.59}$ & $\val{0.38}$ & $\val{0.43}$ & $\val{0.66}$ \\
$z_{\rm mX}$ & $\val{0.26}$ & $\val{0.26}$ & $\val{0.23}$ & $\val{0.26}$ & $\val{0.37}$ \\
\hline
$\chi^2_{\min}$ & $\val{1072.37}$ & $\val{1071.41}$ & $\val{1071.43}$ & $\val{1070.98}$ & $\val{1071.24}$ \\
$k$ & $7$ & $8$ & $8$ & $8$ & $8$ \\
$\Delta\chi^2$ & $0$ & $\val{-0.96}$ & $\val{-0.94}$ & $\val{-1.39}$ & $\val{-1.13}$ \\
$\Delta$AIC & $0$ & $\val{+1.04}$ & $\val{+1.06}$ & $\val{+0.61}$ & $\val{+0.87}$ \\
$\Delta$BIC & $0$ & $\val{+6.14}$ & $\val{+6.16}$ & $\val{+5.72}$ & $\val{+5.97}$ \\
$\ln B_{\rm BIC}$ & $0$ & $\val{-3.07}$ & $\val{-3.08}$ & $\val{-2.86}$ & $\val{-2.99}$ \\
%BIC-based preference & ref. & moderate, $\Lambda$CDM & moderate, $\Lambda$CDM & moderate, $\Lambda$CDM & moderate, $\Lambda$CDM \\
$\Delta\chi^2_{\rm cons}$ ($\nu$) & $\val{0.78}$ (3) & $\val{0.70}$ (5) & $\val{0.43}$ (5) & $\val{0.17}$ (5) & $\val{0.78}$ (5) \\
\hline
%$n=0$ / $n=-1$ [$\sigma$] & $-$ & $-$ & $\val{2.6}$ / $\val{1.2}$ & $\val{2.4}$ / $\val{1.3}$ & $\val{1.0}$ / $\val{1.8}$ \\
%\hline
\end{tabular}
\end{table*}

%%%%%%%%%%%%%%%%%%%%%%%%%%%%%%%%%%%%%%%%%%%%%
\subsection{Model Comparison with $\Lambda$CDM}
\label{sec:res_modelsel}

For the principal CC+PantheonPlus+$\theta_{\rm BAO}$ combination, none of
the three Scaling prescriptions is favoured over flat $\Lambda$CDM by the
information criteria. The Scaling fits improve
the minimum $\chi^2$ relative to flat $\Lambda$CDM by
$\Delta\chi^2=\val{-0.94}$, $\val{-1.39}$, and $\val{-1.13}$ for
\Lpre, \Cpre, and \Rpre, respectively. These improvements are
comparable to that obtained for non-flat $\Lambda$CDM
($\Delta\chi^2=\val{-0.96}$), but are small compared with the BIC
penalty for one additional parameter,
$\ln N=\ln(1215)\simeq\val{7.1}$. Consequently,
$\Delta{\rm BIC}=\val{+6.2}$, $\val{+5.7}$, and $\val{+6.0}$ for the
three Scaling prescriptions, respectively, corresponding to a moderate
BIC-based preference for flat $\Lambda$CDM. By contrast,
$\Delta{\rm AIC}=\val{+0.6}$--$\val{+1.1}$ provides little
discrimination between the models (Table~\ref{tab:res_joint}).

The three light-propagation prescriptions themselves achieve very
similar minimum $\chi^2$ values, differing by only $\val{0.45}$,
despite yielding appreciably different constraints on the scaling
index $n$. The present data therefore do not discriminate between the
light-propagation prescriptions on the basis of the minimum $\chi^2$,
and the inferred constraint on $n$ should be interpreted as
conditional on the adopted light-propagation prescription.
%%%%%%%%%%%%%%%%%%%%%%%%%%%%%%%%%%%%%%%%%%%%%%%%%%%%%%%%%%%%%%%%%%%%%%
\ifDESI
\subsection{DESI DR2 BAO}\label{sec:res_DESI}

Table~\ref{tab:res_DESI} lists the constraints from DESI DR2 alone; in
line with Section~\ref{sec:BAO_data}, DESI is not combined with the
other probes. For flat $\Lambda$CDM, DESI alone gives
$\Omega_{m0}=\val{0.298\pm0.008}$, in agreement with
\citet{DESI:2025zgx}.

\textit{Template prescriptions.}
The template prescriptions achieve lower minimum $\chi^2$ values than
flat $\Lambda$CDM, with
$\Delta\chi^2=\val{-4.38}$ and $\val{-4.01}$ for \Lpre\ and \Cpre,
respectively. After accounting for the additional parameter, the
corresponding differences are
$\Delta{\rm BIC}=\val{-1.82}$ and $\val{-1.45}$.
The DESI constraints, however, favour high matter fractions,
$\Omega^{\mathcal D}_{m0}=\val{0.565\pm0.022}$ (\Lpre) and
$\val{0.470\pm0.011}$ (\Cpre), together with
$n=\val{-0.834\pm0.085}$ and $\val{-0.739\pm0.095}$, respectively.
The matter fractions differ from the corresponding
CC+PantheonPlus+$\theta_{\rm BAO}$ constraints of
Table~\ref{tab:res_joint} by $\val{4.1}\sigma$ and $\val{2.6}\sigma$,
whereas the scaling indices differ by only $\val{0.6}\sigma$ and
$\val{0.3}\sigma$, respectively. These significances are calculated
from the differences of the one-dimensional marginal means, treating
the DESI and CC+PantheonPlus+$\theta_{\rm BAO}$ datasets as independent.

\textit{Statistical-homogeneity prescription.}
For \Rpre, DESI gives
$\Omega^{\mathcal D}_{m0}=\val{0.298\pm0.009}$ and
$n=\val{-0.159\pm0.187}$.
The matter-density constraint is nearly identical to the
flat-$\Lambda$CDM result, while the additional scaling degree of
freedom produces only a modest reduction in the minimum $\chi^2$,
$\Delta\chi^2=\val{-0.84}$, and
$\Delta{\rm BIC}=\val{+1.73}$.
The DESI constraints are also consistent with the
CC+PantheonPlus+$\theta_{\rm BAO}$ results, differing by only
$\val{0.1}\sigma$ in $\Omega^{\mathcal D}_{m0}$ and
$\val{0.5}\sigma$ in $n$.

%\textit{Interpretation.}
The comparison shows that the apparent consistency between DESI and
the other probes depends strongly on the adopted light-propagation
prescription. The separation in $\Omega^{\mathcal D}_{m0}$ is largest
for \Lpre, is reduced for the curvature-matched prescription \Cpre,
and is not significant for the statistical-homogeneity prescription
\Rpre. Since the averaged Scaling dynamics are common to all three
cases, this prescription dependence originates from the different
mappings between the averaged geometry and the BAO observables, rather
than from the background expansion law alone.

This comparison should nevertheless be interpreted with caution. In
the template prescriptions, the radial BAO prediction additionally
depends on the identification of the line-of-sight BAO ruler
[Equation~(\ref{eq:DHTM})], while the DESI measurements themselves
are obtained through a fiducial-FLRW-based compression. These
model-dependent aspects motivate treating DESI DR2 here as a separate
consistency test rather than including it in the principal
CC+PantheonPlus+$\theta_{\rm BAO}$ combination.
The recent observational closure of \citet{Buchert:2026desi} adopts the
statistical-homogeneity redshift relation. As a robustness check, Buchert
also performs a reconstruction restricted to radial BAO measurements,
thereby avoiding the dependence on angular-diameter-distance modelling.
In the evolving-curvature template prescriptions considered here,
however, the radial BAO observable itself remains sensitive to the
adopted redshift mapping and the assumed behaviour of the BAO ruler
[Equation~(\ref{eq:DHTM})].
%\end{newtext}

\begin{table*}
\centering
\caption{DESI DR2 constraints from DESI alone ($N=13$). $\Delta\chi^2$,
$\Delta$AIC and $\Delta$BIC are relative to flat $\Lambda$CDM.
Template-metric results assume the coordinate-ruler radial mapping of
Equation~(\ref{eq:DHTM}).}
\label{tab:res_DESI}
\renewcommand{\arraystretch}{1.25}
\setlength{\tabcolsep}{3.5pt}
\begin{tabular}{lcccccc}
\hline\hline
Model & $\Omega_{m0}$ & $n$ or $\Omega_{k0}$ & $\chi^2_{\min}$ & $\Delta\chi^2$ & $\Delta$AIC & $\Delta$BIC \\
\hline
flat $\Lambda$CDM & $\val{0.298\pm0.008}$ & $-$ & $\val{10.54}$ & 0 & 0 & 0 \\
non-flat $\Lambda$CDM & $\val{0.293\pm0.012}$ & $\val{+0.024\pm0.040}$ & $\val{10.23}$ & $\val{-0.31}$ & $\val{+1.69}$ & $\val{+2.26}$ \\
Scaling \Lpre & $\val{0.565\pm0.022}$ & $\val{-0.834\pm0.085}$ & $\val{6.16}$ & $\val{-4.38}$ & $\val{-2.38}$ & $\val{-1.82}$ \\
Scaling \Cpre & $\val{0.470\pm0.011}$ & $\val{-0.739\pm0.095}$ & $\val{6.53}$ & $\val{-4.01}$ & $\val{-2.01}$ & $\val{-1.45}$ \\
Scaling \Rpre & $\val{0.298\pm0.009}$ & $\val{-0.159\pm0.187}$ & $\val{9.70}$ & $\val{-0.84}$ & $\val{+1.16}$ & $\val{+1.73}$ \\
\hline
\end{tabular}
\end{table*}
\fi
%%%%%%%%%%%%%%%%%%%%%%%%%%%%%%%%%%%%%%%%%%%
%%%%%%%%%%%%%%%%%%%%%%
\begin{figure*}[t]
\centering
\includegraphics[width=\textwidth]{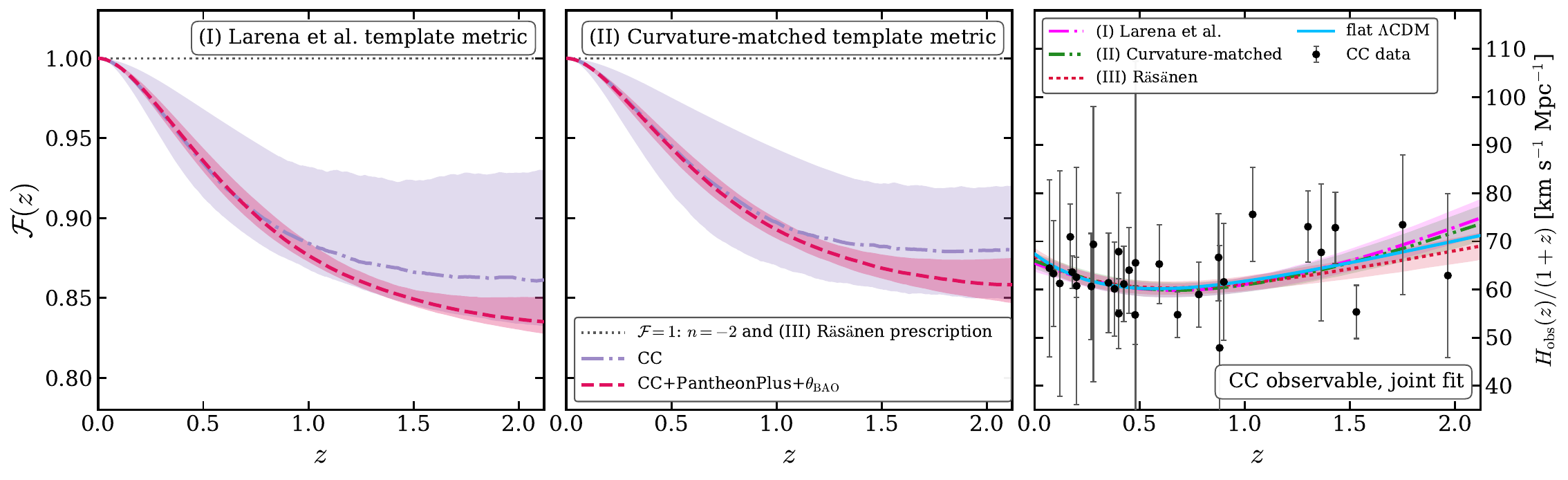}
\caption{Cosmic-chronometer observable in the three prescriptions.
Left and middle panels show the template-metric correction factor $\mathcal F(z)$ for CC alone
and CC+PantheonPlus+$\theta_{\rm BAO}$ (median and 68\% range over
posterior samples); the dotted line $\mathcal F=1$ corresponds to $n=-2$
and, identically, to prescription \Rpre.  Right panel shows predicted
$H_{\rm obs}(z)/(1+z)$, with $H_{\rm obs}\equiv-(1+z)^{-1}dz/dt$, for the
joint CC+PantheonPlus+$\theta_{\rm BAO}$ posterior in the three
prescriptions and in flat $\Lambda$CDM, compared with the 30 CC
measurements.}
\label{fig:Fz}
\end{figure*}
%%%%%%%%%%%%%%%%%%%%%%%%%%%%
\subsection{The Cosmic-Chronometer Correction}
\label{sec:res_F}

Figure~\ref{fig:Fz} shows the template-metric factor
$\mathcal F(z)$ and its effect on the chronometer observable.
For the joint posterior of \Cpre,
$\mathcal F(2)=\val{0.859^{+0.015}_{-0.010}}$, corresponding to a
$\simeq\val{14}\%$ reduction relative to $\mathcal F=1$ at $z\simeq2$.
For \Lpre, where the curvature amplitude is fixed to unity,
$\mathcal F(2)=\val{0.837^{+0.014}_{-0.007}}$, corresponding to a
$\simeq\val{16}\%$ reduction.
The chronometer-only posteriors give broader bands but similar central
values, with $\mathcal F(2)=\val{0.862}$ and $\val{0.880}$ for
\Lpre\ and \Cpre, respectively.
The curvature-matched normalisation therefore reduces the magnitude
of the chronometer correction relative to \Lpre.
No corresponding factor appears in \Rpre, where the chronometer
observable is identified directly with $H_{\mathcal D}$.

The consequence for the observable is shown in the right panel of Figure~\ref{fig:Fz}.
Below $z\simeq1$, the three Scaling prescriptions and flat
$\Lambda$CDM predict similar values of
$-(1+z)^{-1}dz/dt$. At higher redshift the predictions separate.
For the joint-fit parameters, at $z=2$ the template prescriptions give
$H_{\rm obs}\simeq\val{219}$ and $\val{216}$\,km\,s$^{-1}$\,Mpc$^{-1}$
for \Lpre\ and \Cpre, respectively, compared with
$\val{204}$\,km\,s$^{-1}$\,Mpc$^{-1}$ for \Rpre\ and
$\val{210}$\,km\,s$^{-1}$\,Mpc$^{-1}$ for flat $\Lambda$CDM.

The lower present-day expansion-rate normalisation of the template
prescriptions,
$H_{\mathcal D0}\simeq\val{65.5}$--$\val{65.9}$\,km\,s$^{-1}$\,Mpc$^{-1}$,
compared with $\val{67.1}$ in \Rpre\ and $\val{67.4}$ in flat
$\Lambda$CDM, is not generated by the chronometer factor
$\mathcal F$ itself. Indeed, setting $\mathcal F=1$ lowers
$H_{\mathcal D0}$ further, by approximately $\val{6}\%$
(Appendix~\ref{app:Fz_robustness}). The lower normalisation therefore
emerges from the joint constraints when the template light-propagation
mapping is used for the distance probes, with the chronometers providing
the absolute expansion-rate information.

All four models describe the chronometer data comparably well, with
$\chi^2\simeq\val{15.1}$, $\val{15.0}$, $\val{14.7}$, and
$\val{14.5}$ for \Lpre, \Cpre, \Rpre, and flat $\Lambda$CDM,
respectively. CC alone therefore provides little discriminatory power
between the light-propagation prescriptions. Its importance in the
joint analysis lies instead in supplying absolute expansion-rate
information and, for the template prescriptions, in the
prescription-dependent mapping between $H_{\mathcal D}$ and the
observed chronometer quantity.
%%%%%%%%%%%%%%%%%%%%%%%%%%%%%%%%%%%%%%%%%%%%%%%%%%%%%%%%%
%%%%%%%%%%%%%%%%%%%%%%%%%%%%%%%%%%
\begin{figure*}[t]
\centering
\begin{minipage}{0.49\textwidth}
\centering
\includegraphics[width=\linewidth]{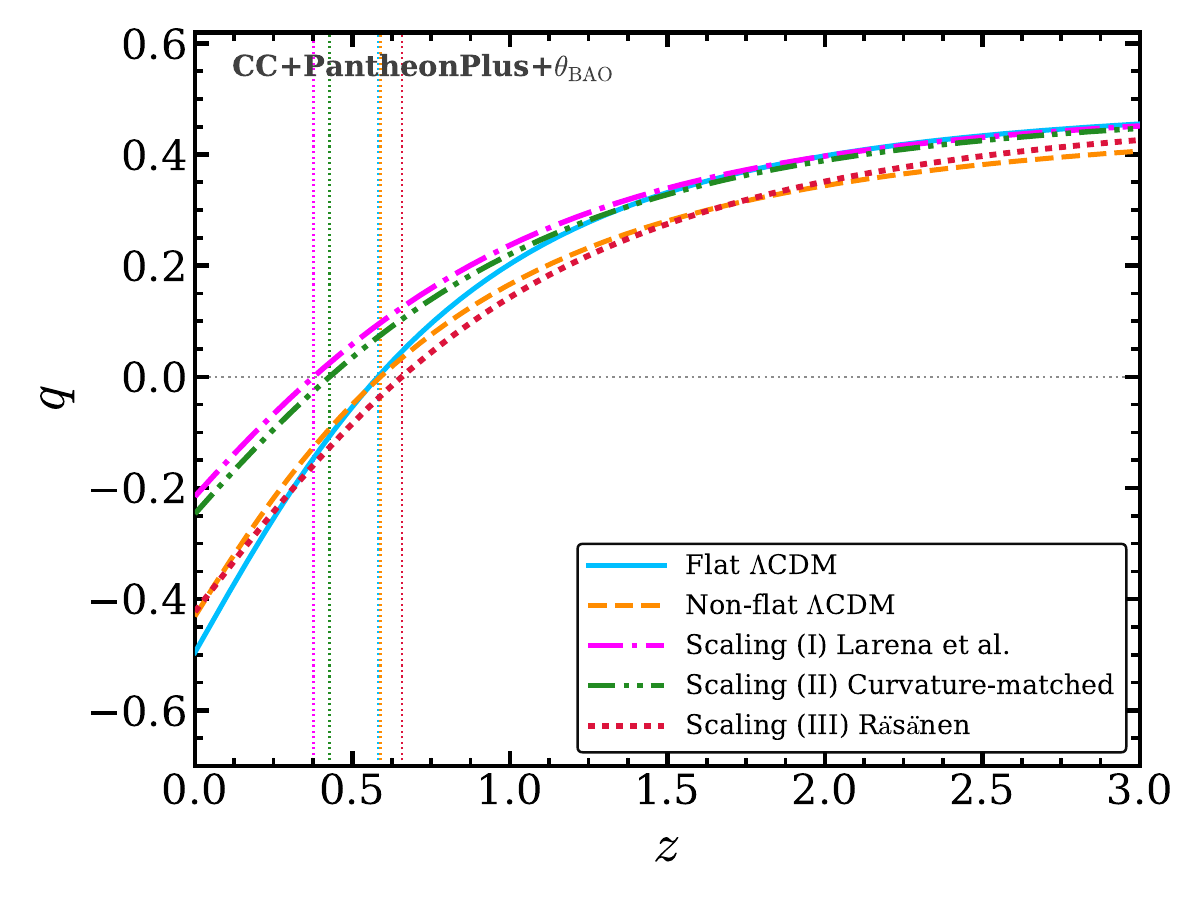}
\\(a)
\end{minipage}
\hfill
\begin{minipage}{0.49\textwidth}
\centering
\includegraphics[width=\linewidth]{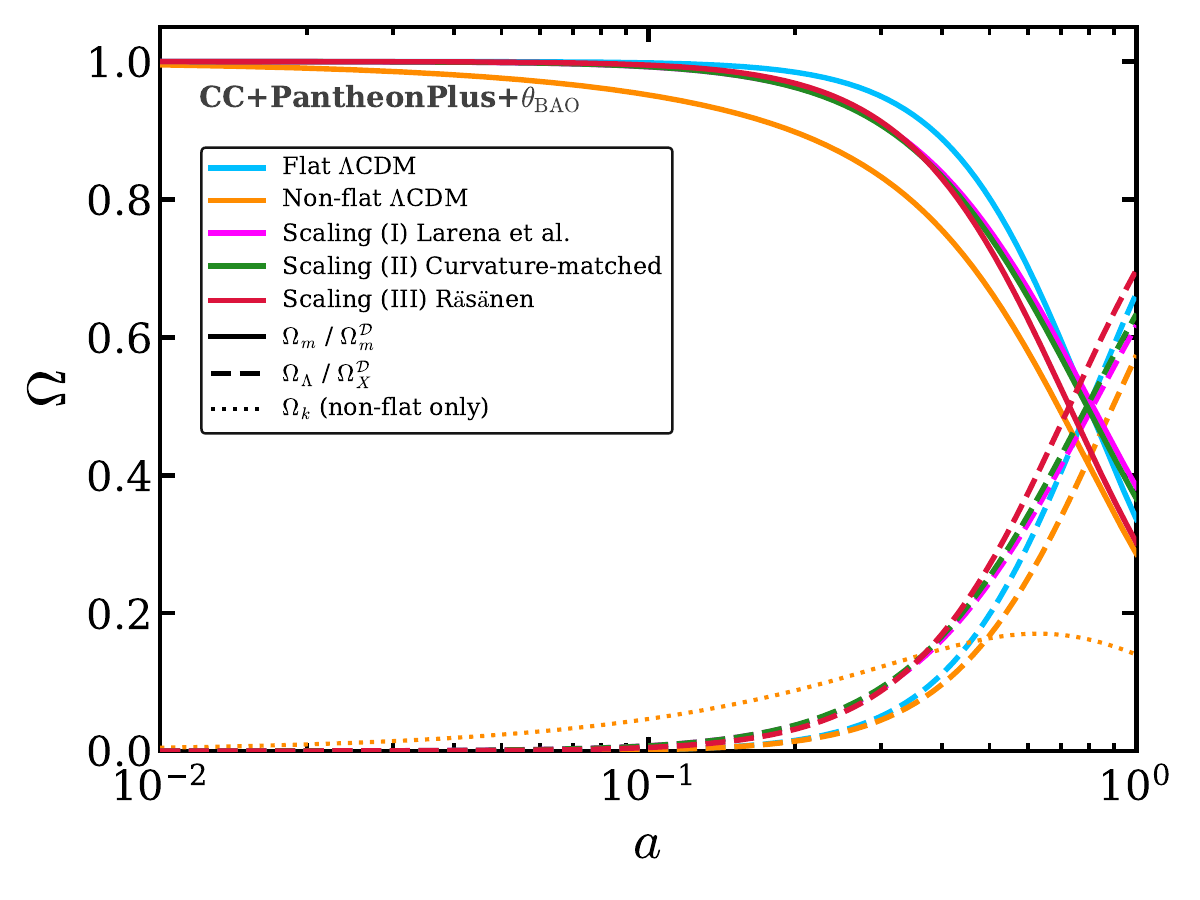}
\\(b)
\end{minipage}
\caption{(a) Deceleration parameter and (b) effective density
parameters for flat and non-flat $\Lambda$CDM and for the scaling
model in the three prescriptions, at the joint
CC+PantheonPlus+$\theta_{\rm BAO}$ posterior means. For the scaling
model $q_{\mathcal D}$ is a function of $a_{\mathcal D}$ and is plotted
against the observed redshift through the prescription-specific
mapping ($1+z=\hat k^0/a_{\mathcal D}$ for \Lpre\ and \Cpre,
$1+z=1/a_{\mathcal D}$ for \Rpre). Vertical dotted lines mark the
transition redshifts $z_{\rm tr}$. In panel (b), solid lines show
$\Omega_m$ ($\Omega^{\mathcal D}_m$), dashed lines $\Omega_\Lambda$
($\Omega^{\mathcal D}_X$), and the dotted line $\Omega_k$ for non-flat
$\Lambda$CDM. Since $\Omega^{\mathcal D}_m$ and $\Omega^{\mathcal D}_X$
depend only on $a_{\mathcal D}$, the three scaling curves in (b) differ
only through the fitted $(\Omega^{\mathcal D}_{m0},n)$.}
\label{fig:qz_omega}
\end{figure*}
%%%%%%%%%%%%%%%%%%%%%%%%%%%%%%%%%%%%%%%%%
\subsection{Expansion History and Derived Quantities}
\label{sec:res_derived}

Figure~\ref{fig:qz_omega} shows the deceleration parameter and the
effective density parameters evaluated at the joint posterior means.
In the template prescriptions the scaling model enters acceleration
late and accelerates only weakly today:
$z_{\rm tr}=\val{0.38}$ and $q_0=\val{-0.22}$ for \Lpre, and
$z_{\rm tr}=\val{0.43}$ and $q_0=\val{-0.25}$ for \Cpre, with
$w^{\mathcal D}_X=\val{-0.77}$ and $\val{-0.79}$, respectively.
Mapping $a_{\mathcal D}$ to the observed redshift through
$1+z=\hat{k}^0/a_{\mathcal D}$ rather than
$1+z=1/a_{\mathcal D}$ changes $z_{\rm tr}$ by only
$\simeq\val{0.01}$. The late transition therefore primarily reflects
the fitted $(\Omega^{\mathcal D}_{m0},n)$, namely a larger matter
fraction and an effective dark sector with $w^{\mathcal D}_X>-1$,
rather than the redshift mapping itself.

In \Rpre, the expansion history is considerably closer to that of
flat $\Lambda$CDM:
$z_{\rm tr}=\val{0.66}$,
$q_0=\val{-0.42}$, and
$w^{\mathcal D}_X=\val{-0.88\pm0.12}$, compared with
$z_{\rm tr}=\val{0.58}$ and $q_0=\val{-0.50}$ for flat
$\Lambda$CDM. The lower matter fraction in \Rpre,
$\Omega^{\mathcal D}_{m0}\simeq\val{0.30}$, shifts the onset of
acceleration to slightly higher redshift than in flat $\Lambda$CDM,
while its less negative $w^{\mathcal D}_X$ results in weaker
acceleration at the present epoch.

Panel~(b) of Figure~\ref{fig:qz_omega} shows the corresponding
evolution of the effective density parameters. Since
$\Omega^{\mathcal D}_X\propto
a_{\mathcal D}^{n}/E_{\mathcal D}^{2}$ with $n<0$, the effective
dark-sector density parameter decreases toward the past more slowly than
$\Omega_\Lambda$ does in $\Lambda$CDM, so that the $X$ sector contributes a
larger fraction of the effective density budget at intermediate scale
factors. Matter domination is
nevertheless recovered as $a_{\mathcal D}\rightarrow0$ because
$n>-3$. Matter--dark-sector equality occurs at
$z_{\rm mX}=\val{0.23}$ (\Lpre),
$\val{0.26}$ (\Cpre), and
$\val{0.37}$ (\Rpre), compared with
$\val{0.26}$ in flat $\Lambda$CDM. Because the three prescriptions
share the same averaged dynamical equations, their curves in
panel~(b) differ only through the fitted
$(\Omega^{\mathcal D}_{m0},n)$.

Although the combined effective sector
$\Omega^{\mathcal D}_{X0}\simeq0.6$--$0.7$ plays the dynamical role of
dark energy, it is dominated by the averaged-curvature contribution.
From Equation~(\ref{eq:OmegaR_OmegaX}), the joint posterior means imply
$\Omega^{\mathcal D}_{\mathcal R0}=\val{0.82}$,
$\val{0.85}$, and $\val{0.99}$, and
$\Omega^{\mathcal D}_{\mathcal Q0}=\val{-0.20}$,
$\val{-0.21}$, and $\val{-0.29}$ for \Lpre, \Cpre, and \Rpre,
respectively. With the sign conventions of the Buchert equations,
these correspond to negative averaged spatial curvature and positive
kinematical backreaction, with the magnitude of the latter contribution
approximately $\val{3}$--$\val{4}$ times smaller.

The averaged curvature should not be identified directly with the
FLRW curvature parameter constrained by the CMB. In the template
prescriptions it enters the light-propagation construction through
$\kappa_{\mathcal D}$, whereas in \Rpre\ it affects the observables
through the averaged expansion history
\citep{Rasanen:2008be,Heinesen:2020sre}. Nevertheless, the large values
of $\Omega^{\mathcal D}_{\mathcal R0}$ quantify the substantial
departure of the averaged geometry from spatial flatness required by
these Scaling solutions and are substantially larger than the
curvature/backreaction amplitudes typically obtained in perturbative
treatments and relativistic simulations
\citep{Buchert:2011sx,Adamek:2014gva}.

The inferred present-day expansion-rate normalisation is lower in the
template prescriptions,
$H_{\mathcal D0}\simeq\val{65.5}$--$\val{65.9}$\,km\,s$^{-1}$\,Mpc$^{-1}$,
than in \Rpre\ ($\val{67.1}$) and flat $\Lambda$CDM
($\val{67.4}$). As discussed in Section~\ref{sec:res_F}, this lower
normalisation is not generated by the chronometer correction itself:
setting $\mathcal F=1$ lowers $H_{\mathcal D0}$ further
(Appendix~\ref{app:Fz_robustness}). The inferred values do not shift
toward the SH0ES determination; for example, the \Rpre\ value lies
approximately $\val{3.0}\sigma$ below SH0ES if the two quantities are
compared directly \citep{Riess:2021jrx}.

The effective ruler scale inferred from
CC+PantheonPlus+$\theta_{\rm BAO}$ is
$r_d\simeq\val{156}$\,Mpc for both flat $\Lambda$CDM and \Rpre, and
$\simeq\val{160}$--$\val{161}$\,Mpc for the two template
prescriptions. These values lie approximately $\val{2}\sigma$ above
the Planck-inferred value for flat $\Lambda$CDM and \Rpre, and about
$\val{3}\sigma$ above it for the template prescriptions \citep{Planck:2018vyg}. Since a
similarly elevated value is already obtained in flat $\Lambda$CDM,
this shift cannot be attributed specifically to the backreaction model
and instead reflects the combination of CC, PantheonPlus, and the
angular-BAO dataset used here. For the scaling models,
$H_{\mathcal D0}$ and the phenomenologically inferred $r_d$ should in
any case be compared with their FLRW counterparts with caution, since
such a comparison requires a consistent modelling of the relation
between the averaged late-time geometry and the early-Universe ruler.
%%%%%%%%%%%%%%%%%%%%%%%%
\section{Comparison with Previous Studies}\label{sec:previous}

Table~\ref{tab:previous} compares our constraints with earlier
observational studies of the coupled Scaling solutions. Such a
comparison requires care because both the datasets and the adopted
light-propagation constructions differ between analyses. As shown in
Section~\ref{sec4}, even for identical averaged dynamics and datasets,
changing the light-propagation prescription can shift the inferred
scaling index by approximately one posterior standard deviation.

\textit{Template-metric analyses.}
\citet{Larena:2008be} introduced the template-metric prescription
\Lpre\ and confronted the Scaling solutions with SNLS supernovae and
the positions of the CMB peaks. They obtained a relatively large
effective matter fraction,
$\Omega^{\mathcal D}_{m0}=0.38$ at the best fit and $0.397$ after
marginalisation, together with $n=0.12$ and $0.5$, respectively.
Our \Lpre\ constraint,
$\Omega^{\mathcal D}_{m0}=\val{0.383\pm0.039}$, is remarkably similar
in its matter fraction, although our present low-redshift combination
favours a negative scaling index,
$n=\val{-0.68\pm0.26}$.

Applying the same template prescription to a compilation of
38 expansion-rate measurements, \citet{Cao:2017wlq} obtained
$n=-1.22^{+0.68}_{-0.41}$ and a much lower matter fraction,
$\Omega^{\mathcal D}_{m0}=0.12^{+0.04}_{-0.02}$, and argued that the
template-curvature prescription required revision
\citep[see also][]{Yao:2022znd}.
Our CC-only fit using \Lpre\ does not reproduce this low matter
fraction, giving
$\Omega^{\mathcal D}_{m0}=\val{0.330\pm0.084}$.
The discrepancy therefore cannot be attributed to the curvature
normalisation alone. Relevant differences include the data
compilation---in particular, the inclusion of radial-BAO $H(z)$
measurements in \citet{Cao:2017wlq}---and the treatment of the mapping
between the template redshift and the observed expansion-rate
quantity discussed in Section~\ref{sec:res_F}.
The original \Lpre\ normalisation nevertheless fixes the amplitude of
the curvature contribution to the template metric independently of
the dynamically inferred averaged curvature, which motivates the
curvature-matched prescription \Cpre\ considered here.

Using the JLA supernova sample, \citet{Desgrange:2019npu} obtained
$n=-1.0^{+0.7}_{-0.6}$ and
$\Omega^{\mathcal D}_{m0}=0.24^{+0.13}_{-0.24}$ with the
template-metric construction. Their broad constraints overlap the
parameter region found here, and their preferred scaling index is
likewise negative.
\citet{Heinesen:2020sre} considered a construction that, in terms of
the classification adopted in this work, combines a curvature
normalisation corresponding to \Cpre\ with the redshift relation
$1+z=1/a_{\mathcal D}$ used in \Rpre, while fixing $n=-1$ rather than
fitting it. Their construction therefore coincides with neither of
the prescriptions considered here.

\textit{Statistical-homogeneity analyses.}
For expansion-rate data, the alternative analysis of
\citet{Cao:2017wlq} using $1+z=1/a_{\mathcal D}$ and
$H(z)=H_{\mathcal D}$ corresponds, for this observable, to our
prescription \Rpre. They obtained
$n=0.02^{+0.69}_{-0.66}$ and
$\Omega^{\mathcal D}_{m0}=0.25\pm0.03$, compared with our CC-only
constraints
$n=\val{+0.57\pm1.54}$ and
$\Omega^{\mathcal D}_{m0}=\val{0.304^{+0.070}_{-0.062}}$.
Both CC-only analyses are compatible with $n=0$, although our
posterior is only weakly informative; the smaller uncertainties in
\citet{Cao:2017wlq} partly reflect the radial-BAO measurements included
in their 38-point compilation. More significantly, our joint \Rpre\
constraint, $n=\val{-0.36\pm0.35}$, remains substantially closer to
$n=0$ than the corresponding template-metric constraints.
This behaviour is consistent with the statistical-homogeneity
framework of \citet{Rasanen:2008be}, in which the distance--redshift
relation is closely tied to the averaged expansion history, and with
the expectation discussed by \citet{Koksbang:2021qqc} that cosmic
chronometers probe the averaged expansion rate.

The leading-order perturbative scaling,
$n=-1$ \citep{Li:2007ci,Larena:2008be}, lies
$\val{1.2}$--$\val{1.3}\sigma$ from our template-metric constraints
and $\val{1.8}\sigma$ from the \Rpre\ constraint for
CC+PantheonPlus+$\theta_{\rm BAO}$; the supernova-only result of
\citet{Desgrange:2019npu} is centred close to this value.
Thus, the fitted scaling exponent itself remains compatible with the
leading perturbative expectation. The required amplitude is a
separate issue: the joint fits require an effective dark-sector
fraction
$\Omega^{\mathcal D}_{X0}\simeq\val{0.6}$--$\val{0.7}$,
substantially larger than expected from perturbative backreaction
estimates \citep{Buchert:2011sx,Adamek:2014gva}. A perturbative
scaling exponent therefore does not by itself imply a perturbative
amplitude for the effective dark sector.

%\begin{newtext}
The observational closure of \citet{Buchert:2026desi} provides a
complementary approach, adopting the evolving dark-energy equation of
state inferred from DESI DR2 combinations as the closure condition of the
averaged equations. Whereas our coupled scaling ansatz yields a constant
effective equation of state by construction, this alternative closure
allows the ratio of kinematical backreaction to averaged curvature to
evolve and can accommodate an effective phantom-divide crossing.
%\end{newtext}

\textit{Standard analyses.}
As a check on the likelihood implementation, our standard
$\Lambda$CDM fits are consistent with the corresponding published
analyses. PantheonPlus alone gives
$\Omega_{m0}=\val{0.342\pm0.021}$, compared with
$0.334\pm0.018$ obtained by \citet{Brout:2022vxf}; the small shift is
consistent with our use of $z_{\rm CMB}$ rather than $z_{\rm HD}$
(Sections~\ref{sec:SN_data} and \ref{sec:res_individual}). DESI alone gives
$\Omega_{m0}=\val{0.298\pm0.008}$
\citep[cf.][]{DESI:2025zgx}, while the chronometer fit gives
$H_0=\val{67.7\pm3.1}$\,km\,s$^{-1}$\,Mpc$^{-1}$
\citep[cf.][]{Moresco:2022phi}.
The agreement of these reference fits with published results indicates
that the prescription-dependent differences found for the Scaling
models are unlikely to arise from a common bias in our implementation
of the standard likelihoods.
%%%%%%%%%%%%%%%%%%%%%%%%%%%%%%%%
\begin{table*}[t]
\centering
\caption{Comparison with previous constraints on the coupled
scaling solutions. PP denotes PantheonPlus. ``Presc.'' is the
light-propagation prescription in the notation of
Section~\ref{sec:light}; ``$1+z=1/a_{\mathcal D}$'' denotes fits that,
for the data used, are equivalent to \Rpre. The entries for this work
are repeated from Tables~\ref{tab:res_individual} and
\ref{tab:res_joint} for direct comparison.}
\label{tab:previous}
\renewcommand{\arraystretch}{1.25}
\setlength{\tabcolsep}{5pt}
\begin{tabular}{lllcc}
\hline\hline
Study & Data & Presc. & $n$ & $\Omega^{\mathcal D}_{m0}$ \\
\hline
\citet{Larena:2008be}$^{a}$ & SNLS + CMB peaks & \Lpre & $0.12$, $0.5$ & $0.38$, $0.397$ \\
\citet{Cao:2017wlq} & 38 $H(z)$ & \Lpre & $-1.22^{+0.68}_{-0.41}$ & $0.12^{+0.04}_{-0.02}$ \\
\citet{Desgrange:2019npu} & JLA & \Lpre & $-1.0^{+0.7}_{-0.6}$ & $0.24^{+0.13}_{-0.24}$ \\
\citet{Cao:2017wlq} & 38 $H(z)$ & $1+z=1/a_{\mathcal D}$ & $0.02^{+0.69}_{-0.66}$ & $0.25\pm0.03$ \\
\hline
This work & CC & \Lpre & $-0.49\pm1.01$ & $0.330\pm0.084$ \\
This work & CC & \Rpre & $\val{+0.57\pm1.54}$ & $\val{0.304^{+0.070}_{-0.062}}$ \\
This work & CC + PP + $\theta_{\rm BAO}$ & \Lpre & $\val{-0.68\pm0.26}$ & $\val{0.383\pm0.039}$ \\
This work & CC + PP + $\theta_{\rm BAO}$ & \Cpre & $\val{-0.65\pm0.27}$ & $\val{0.366\pm0.039}$ \\
This work & CC + PP + $\theta_{\rm BAO}$ & \Rpre & $\val{-0.36\pm0.35}$ & $\val{0.302\pm0.039}$ \\
\hline
\multicolumn{5}{l}{\footnotesize $^{a}$ Best fit and marginalised value, respectively.}
\end{tabular}
\end{table*}

%%%%%%%%%%%%%%%%%%%%%%%%
\section{Discussion and Conclusions}
\label{sec5}

We have investigated whether late-time cosmic acceleration can be
described by relativistic averaging within Buchert's formalism, using
the coupled Scaling solutions and three prescriptions for connecting
the averaged dynamics to light-cone observables: the template metric
of \citet{Larena:2008be} (\Lpre), a curvature-matched template metric
(\Cpre), and the statistical-homogeneity prescription of
\citet{Rasanen:2008be} (\Rpre). The three prescriptions share the same
averaged expansion law but differ in their redshift, distance, and
expansion-rate mappings, allowing the observational impact of the
light-propagation prescription to be assessed directly.

A first result concerns the construction of the template metric.
The original \Lpre\ prescription uses the normalisation freedom of
constant-curvature spatial slices independently of the dynamically
inferred averaged curvature. Consequently, the curvature entering the
template geometry is not correctly matched to
$\langle\mathcal R\rangle_{\mathcal D}$, and the open-FLRW limit of the
Scaling solutions at $n=-2$ is not recovered. The curvature-matched
prescription \Cpre\ removes both problems. In the template
prescriptions the chronometer observable is
$\mathcal F(z)H_{\mathcal D}$ and the distance--redshift relation
contains the null-geodesic factor $\hat{k}^0$. In \Rpre, by contrast,
$1+z=1/a_{\mathcal D}$, chronometers probe $H_{\mathcal D}$ directly,
and distances follow from the statistical-homogeneity distance
equation. For the Scaling solutions this equation reduces to the
compact form given in Equation~(\ref{eq:rasanen40}).

The principal observational result is that the inferred Scaling
parameters depend appreciably on this choice. Combining cosmic
chronometers, PantheonPlus, and angular BAO gives
\[
 n=\val{-0.68\pm0.26},\qquad
 \Omega^{\mathcal D}_{m0}=\val{0.383\pm0.039}
\]
for \Lpre, and
\[
 n=\val{-0.65\pm0.27},\qquad
 \Omega^{\mathcal D}_{m0}=\val{0.366\pm0.039}
\]
for \Cpre. The corresponding scaling indices lie
$\val{2.6}\sigma$ and $\val{2.4}\sigma$ from $n=0$, respectively.
In \Rpre, the same datasets and averaged dynamics instead give
\[
 n=\val{-0.36\pm0.35},\qquad
 \Omega^{\mathcal D}_{m0}=\val{0.302\pm0.039},
\]
placing the posterior mean only $\val{1.0}\sigma$ from $n=0$.
Changing the curvature normalisation from \Lpre\ to \Cpre\ therefore
has only a modest effect, whereas changing from the template
construction to the statistical-homogeneity prescription produces a
substantially larger shift. The inferred Scaling parameters must
accordingly be regarded as conditional on the adopted
light-propagation prescription.

Despite these parameter shifts, the three prescriptions achieve very
similar minimum $\chi^2$ values. Relative to flat $\Lambda$CDM, the
scaling models improve the joint minimum $\chi^2$ by only
$\val{0.94}$--$\val{1.39}$. The corresponding
$\Delta{\rm AIC}=\val{+0.6}$--$\val{+1.1}$ provides little
discrimination, while
$\Delta{\rm BIC}=\val{+5.7}$--$\val{+6.2}$ moderately favours flat
$\Lambda$CDM after penalising the additional parameter. The three
observational probes are also mutually consistent within each
prescription, with
$\Delta\chi^2_{\rm cons}\leq\val{0.8}$. Thus the current data do not
select among the light-propagation prescriptions through goodness of
fit, even though they lead to appreciably different inferred values of
$n$ and $\Omega^{\mathcal D}_{m0}$.

The chronometer correction associated with the template geometry is
not negligible. At $z=2$ we find
$\mathcal F(2)\simeq\val{0.84}$ for \Lpre\ and
$\val{0.86}$ for \Cpre, corresponding to a
$\simeq\val{14}$--$\val{16}\%$ reduction relative to
$\mathcal F=1$. This correction must therefore be included when cosmic
chronometers are interpreted within the template geometry. It is not,
however, responsible for the lower present-day expansion-rate
normalisation obtained in the template joint fits: setting
$\mathcal F=1$ lowers $H_{\mathcal D0}$ further.

The fitted solutions require a substantial departure of the averaged
geometry from spatial flatness. The joint constraints imply
$\Omega^{\mathcal D}_{\mathcal R0}\simeq\val{0.82}$--$\val{0.99}$
and
$-0.29\lesssim\Omega^{\mathcal D}_{\mathcal Q0}\lesssim-0.20$, corresponding, with our sign conventions,
to negative averaged spatial curvature and positive kinematical
backreaction. The magnitude of the latter contribution is about
$\val{3}$--$\val{4}$ times smaller than that of the averaged curvature.
Although the fitted exponent remains compatible with the
leading-order perturbative scaling $n=-1$, the required effective
dark-sector fraction,
$\Omega^{\mathcal D}_{X0}\simeq\val{0.6}$--$\val{0.7}$, is much larger
than expected from perturbative backreaction estimates
\citep{Buchert:2011sx,Adamek:2014gva}. Compatibility of the scaling
exponent with its perturbative value therefore does not imply a
perturbative amplitude.

The inferred expansion-rate normalisations,
$H_{\mathcal D0}\simeq\val{65.5}$--$\val{67.1}$\,
km\,s$^{-1}$\,Mpc$^{-1}$, do not shift toward the SH0ES determination.
Likewise, the phenomenologically inferred ruler scale is
$r_d\simeq\val{156}$\,Mpc in flat $\Lambda$CDM and \Rpre, and
$\simeq\val{160}$--$\val{161}$\,Mpc in the template prescriptions.
Since an elevated $r_d$ is already obtained in the flat-$\Lambda$CDM
reference fit, it cannot be attributed specifically to backreaction.
Both $H_{\mathcal D0}$ and $r_d$ should, however, be compared with
their FLRW counterparts with caution, because a consistent connection
between the averaged late-time geometry and early-Universe
calibration has not been constructed here.

\ifDESI
DESI DR2 provides an additional consistency test. Analysed separately,
it gives
$\Omega^{\mathcal D}_{m0}=\val{0.565\pm0.022}$ for \Lpre\ and
$\val{0.470\pm0.011}$ for \Cpre, differing from the corresponding
CC+PantheonPlus+$\theta_{\rm BAO}$ constraints by
$\val{4.1}\sigma$ and $\val{2.6}\sigma$, respectively. In \Rpre,
however, DESI gives
$\Omega^{\mathcal D}_{m0}=\val{0.298\pm0.009}$ and
$n=\val{-0.16\pm0.19}$, consistent with the principal low-redshift
combination. The DESI consistency test is therefore itself strongly
dependent on the light-propagation prescription. This comparison
should be interpreted cautiously because the DESI measurements are
obtained using a fiducial-FLRW compression and, in the template
geometry, the radial prediction additionally depends on the
identification of the line-of-sight BAO ruler.
\fi

Several limitations should be kept in mind. None of the three
light-propagation prescriptions is derived from a specific realistic
inhomogeneous spacetime. Prescription \Rpre\ relies on statistical
homogeneity and isotropy, slowly evolving structures, a typical
observer, and negligible null shear \citep{Rasanen:2008be}, whereas
the template prescriptions replace the averaged geometry by an
effective evolving-curvature metric for light propagation. Within our
priors, $-3<n<3$ and $\Omega^{\mathcal D}_{X0}>0$, only negative
averaged curvature is explored. In addition, PantheonPlus calibration
and bias corrections are constructed within an FLRW framework; our
analysis uses $z_{\rm CMB}$ rather than $z_{\rm HD}$, the chronometer
likelihood neglects systematic covariance, and the angular-BAO
measurements are treated as uncorrelated. These limitations should be
addressed before interpreting the phenomenological Scaling solutions
as a complete alternative cosmology.

The central conclusion is therefore not that current observations
select a particular backreaction model, but that the mapping from
averaged dynamics to observables is already a leading theoretical
uncertainty. The same averaged expansion history produces different
chronometer, distance, and BAO predictions depending on how redshift
and light propagation are modelled, and the resulting shifts in the
inferred parameters are comparable to present statistical
uncertainties. 
A particularly useful future test is therefore to
compare expansion-rate and distance measurements at common
redshifts, as in model-independent
consistency tests of the FLRW metric
\citep{Clarkson:2007pz,Boehm:2013qqa,Millard:2026wnd}.
In the template prescriptions, the relation
between these observables is modified by $\hat{k}^0$ and
$\mathcal{F}$, whereas in \Rpre\ the distance follows from
$H_{\mathcal D}$ through the statistical-homogeneity distance
equation rather than the standard FLRW
expansion--curvature relation.
Such comparisons could help distinguish
between the different light-propagation prescriptions.

Future progress will require BAO observables formulated directly in
the relevant geometry, improved treatment of chronometer and
supernova systematics, and a connection between phenomenological
Scaling solutions and realistic structure formation. Combining
independent measurements of expansion and distance with redshift
drift \citep{Koksbang:2021qqc} may then allow the light-propagation
prescription itself, rather than only the parameters conditional on
it, to be tested.
%%%%%%%%%%%%%%%%%%%%%%%%%%%%%%%%%%%%%%%
%=============================================================

\appendix

\section{Analytic Properties of the Scaling Expansion}\label{app:qD}

The condition for accelerated expansion, $q^{\mathcal D}<0$, following
from Equation~(\ref{eq:qD}), reduces to
\begin{equation}
(n+2)\left(\frac{a_{\mathcal D}}{a_{\mathcal D0}}\right)^{n+3} >
\frac{\Omega^{\mathcal D}_{m0}}{1-\Omega^{\mathcal D}_{m0}},
\label{eq:acc_condition}
\end{equation}
for $0<\Omega^{\mathcal D}_{m0}<1$, where
$\Omega^{\mathcal D}_{\mathcal R}+\Omega^{\mathcal D}_{\mathcal Q}
=\Omega^{\mathcal D}_X$ and
$\Omega^{\mathcal D}_{X0}=1-\Omega^{\mathcal D}_{m0}$.
Thus $n>-2$ is necessary for volume acceleration; for $n\leq-2$
acceleration never occurs. For $n>-2$, the transition and
matter--dark-sector equality occur at
\begin{equation}
a_{\rm tr}=
\left[\frac{\Omega^{\mathcal D}_{m0}}
{(n+2)(1-\Omega^{\mathcal D}_{m0})}\right]^{1/(n+3)},
\qquad
a_{\rm mX}=
\left[\frac{\Omega^{\mathcal D}_{m0}}
{1-\Omega^{\mathcal D}_{m0}}\right]^{1/(n+3)},
\label{eq:atr}
\end{equation}
with $a_{\mathcal D0}=1$. At the present epoch,
\begin{equation}
q^{\mathcal D}_0=
\frac{\Omega^{\mathcal D}_{m0}
-(n+2)(1-\Omega^{\mathcal D}_{m0})}{2},
\label{eq:q0_analytic}
\end{equation}
so $q^{\mathcal D}_0<0$ requires
\begin{equation}
n>n^{*}\equiv
\frac{\Omega^{\mathcal D}_{m0}}
{1-\Omega^{\mathcal D}_{m0}}-2 .
\label{eq:nstar}
\end{equation}

These relations hold in all three prescriptions; only the mapping to
observed redshift differs. In \Rpre,
$z_{\rm tr}=1/a_{\rm tr}-1$, giving
$z_{\rm tr}=\val{0.66}$ and $z_{\rm mX}=\val{0.37}$ at the joint posterior
mean (Table~\ref{tab:res_joint}), whereas the template prescriptions
require $1+z=\hat k^0/a_{\mathcal D}$.
%=============================================================
%=============================================================
\section{Curvature Normalisation and the Open-FLRW Limit}
\label{app:kappa}

Write the spatial part of an FLRW metric as
$L^2a^2[dr^2/(1-kr^2)+r^2d\Omega^2]$, with $r$ dimensionless.
Since ${}^{(3)}\!R=6k/(L^2a^2)$ and
$\Omega_k=-c^2{}^{(3)}\!R/(6H^2)$, the choice
$La_0=c/H_0$ implies $k=-\Omega_{k0}$. The invariance under
$r\to\lambda r$, $k\to k/\lambda^2$, and $L\to L/\lambda$
allows one normalisation: either $|k|=1$ with
$La_0=c/(H_0\sqrt{|\Omega_{k0}|})$, or $La_0=c/H_0$ with
$k=-\Omega_{k0}$.

For the template metric, prescription \Cpre\ corresponds to the second
choice and the normalisation of \citet{Heinesen:2020sre} to the first.
The rescaling
$\tilde r=\sqrt{\Omega^{\mathcal D}_{\mathcal R0}}\,r$, where $r$ and $\tilde r$
denote the radial coordinates of \Cpre\ and of \citet{Heinesen:2020sre},
respectively, maps one onto the other, and we have verified numerically that they
give identical distances. Prescription \Lpre\ imposes both
normalisations, yielding Equation~(\ref{eq:ratio}).

At $n=-2$ and $\Omega^{\mathcal D}_{m0}=0.3$, the template curvature is
constant and $\hat k^0=1$. Prescription \Cpre\ reproduces the open-FLRW
result with $\Omega_{k0}=0.7$ to numerical precision, whereas \Lpre\
has curvature radius $c/H_0$ instead of
$c/(H_0\sqrt{0.7})$. The resulting transverse distances differ by
$\val{0.8}\%$ at $z=0.5$ and $\val{4.8}\%$ at $z=2$.
%=============================================================
\section{R\"as\"anen Distance Equation for the Scaling Solutions}
\label{app:rasanen}
\setcounter{equation}{0}
Equation~(\ref{eq:rasanen38}) is Eq.~(38) of \citet{Rasanen:2008be} with the
null shear neglected. Using the Buchert equations to replace
$4\pi G\langle\rho\rangle
=-\dot H_{\mathcal D}
+\langle\mathcal R\rangle_{\mathcal D}/6
+\mathcal Q_{\mathcal D}/2$
(in units $c=1$) and changing variable to
$v=\int dz/H_{\mathcal D}$ gives Eq.~(40) of the same work,
\begin{equation}
\frac{d^2\mathcal D}{dv^2}
=-\left(
\frac{\langle\mathcal R\rangle_{\mathcal D}}{6}
+\frac{\mathcal Q_{\mathcal D}}{2}
\right)(1+z)^{-2}\mathcal D,
\qquad
\mathcal D=(1+z)D_A .
\end{equation}
For the coupled scaling branch,
\begin{equation}
\frac{\langle\mathcal R\rangle_{\mathcal D}}{6}
+\frac{\mathcal Q_{\mathcal D}}{2}
=-H^2_{\mathcal D}
\left(\Omega^{\mathcal D}_{\mathcal R}
+3\Omega^{\mathcal D}_{\mathcal Q}\right)
=\frac{n}{2}H^2_{\mathcal D}\Omega^{\mathcal D}_X
=\frac{n}{2}H^2_{\mathcal D0}
\Omega^{\mathcal D}_{X0}a^n_{\mathcal D}.
\end{equation}
With $a_{\mathcal D}=(1+z)^{-1}$ and, restoring $c$,
$dv=c\,dz/H_{\mathcal D}$, this gives
Equation~(\ref{eq:rasanen40}).

For $n=0$ the right-hand side vanishes and
$\mathcal D=\int c\,dz/H_{\mathcal D}$, recovering the flat-$\Lambda$CDM distance;
for $n=-2$ it reduces to the FLRW equation with constant curvature
$K=-\Omega^{\mathcal D}_{X0}H^2_{\mathcal D0}/c^2$, recovering the
open-FLRW distance. We have verified numerically that
Equations~(\ref{eq:rasanen38}) and (\ref{eq:rasanen40}) agree to
$10^{-10}$ over the prior range.
%=============================================================
%=============================================================
\section{Robustness to the Cosmic-Chronometer Correction}
\label{app:Fz_robustness}

\begin{figure*}[t]
\centering
\begin{minipage}{0.49\textwidth}
\centering
\includegraphics[width=\linewidth]{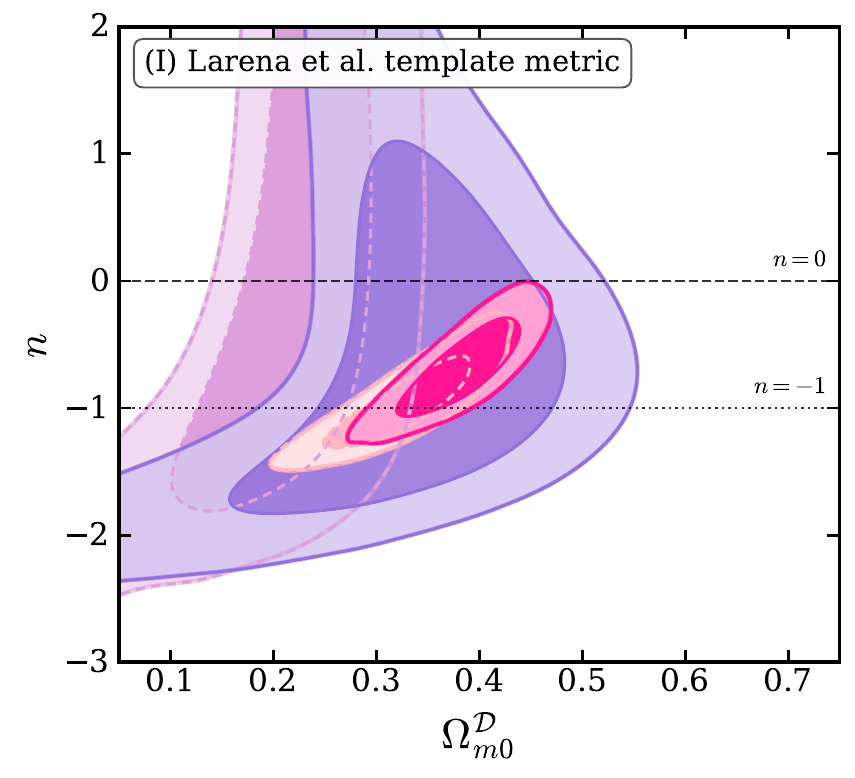}
\end{minipage}
\hfill
\begin{minipage}{0.49\textwidth}
\centering
\includegraphics[width=\linewidth]{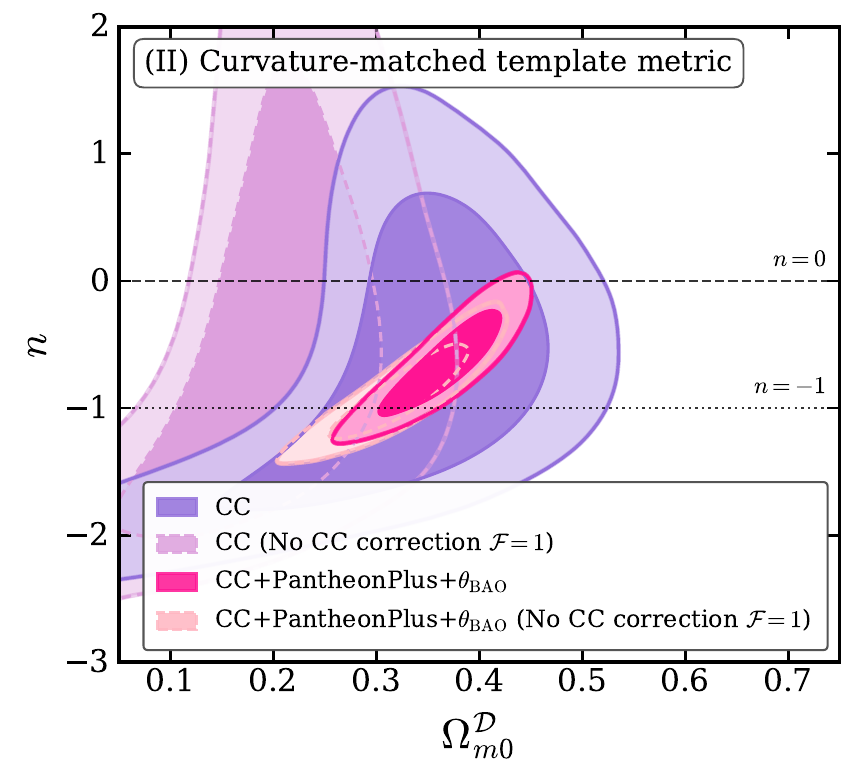}
\end{minipage}
\caption{Effect of the CC correction $\mathcal F(z)$ on the
$68\%$ and $95\%$ contours in the
$(\Omega_{m0}^{\mathcal D},n)$ plane for \Lpre\ (left) and \Cpre\
(right). Dark contours include the correction and lighter dashed
contours set $\mathcal F=1$. Purple denotes CC alone and pink the joint
CC+PantheonPlus+$\theta_{\rm BAO}$ constraints. Horizontal lines mark
$n=0$ and $n=-1$.}
\label{fig:contour_Fz_effect}
\end{figure*}

To assess the impact of the template-metric correction $\mathcal F(z)$,
we repeat the CC-only and joint CC+PantheonPlus+$\theta_{\rm BAO}$
analyses for \Lpre\ and \Cpre\ with $\mathcal F=1$ in the CC
likelihood, leaving the distance likelihoods unchanged. Prescription
\Rpre\ requires no such test because $\mathcal F=1$ identically.
The resulting constraints are shown in
Figure~\ref{fig:contour_Fz_effect}.

For CC alone, setting $\mathcal F=1$ lowers
$\Omega_{m0}^{\mathcal D}$ from $\val{0.330\pm0.084}$ to
$\val{0.218\pm0.061}$ in \Lpre\ and from
$0.328\pm0.085$ to $\val{0.203\pm0.066}$ in \Cpre,
corresponding to shifts of $\val{1.1}\sigma$ and $\val{1.2}\sigma$.
The shifts in $n$ and $H_{\mathcal D0}$ remain below
$\val{0.6}\sigma$ because CC alone constrains them weakly.

In the joint analysis, setting $\mathcal F=1$ lowers
$H_{\mathcal D0}$ from $\val{65.5\pm1.7}$ to
$\val{61.7\pm1.6}$ in \Lpre\ and from $\val{65.9\pm1.7}$ to
$\val{62.3\pm1.6}$~km\,s$^{-1}$\,Mpc$^{-1}$ in \Cpre,
shifts of $\val{1.6}\sigma$ and $\val{1.5}\sigma$.
Correspondingly, $r_d$ increases by about $\val{6}\%$.
The shifts in $\Omega_{m0}^{\mathcal D}$ are
$\val{1.5}\sigma$ and $\val{1.0}\sigma$, while those in $n$ are
$\val{1.1}\sigma$ and $\val{0.8}\sigma$ for \Lpre\ and \Cpre,
respectively. Throughout this appendix, shifts are quoted as the difference of the
marginal means divided by the two posterior standard deviations added in
quadrature, as in Section~\ref{sec:res_DESI}; since the two analyses share
the same data, these numbers are indicative only.

Thus, the CC correction is not negligible: omitting it shifts
$H_{\mathcal D0}$ and $r_d$ appreciably and also affects the inferred
$(\Omega_{m0}^{\mathcal D},n)$. The $\mathcal F=1$ test should not,
however, be identified with \Rpre, which also changes the redshift and
distance mappings.
\begin{acknowledgments}
ZD is supported by the Korea Institute for Advanced Study (KIAS) under grant No.~6G097301. SA is supported by a KIAS Individual Grant (PG055703). It is a pleasure to thank Changbom Park for useful discussions. Some of the numerical computations were performed on the KIAS Center for Advanced Computation (CAC) cluster. Claude (Opus 5.5, Anthropic) was used to assist with the development and debugging of numerical codes and the editing of parts of the manuscript. All AI-assisted outputs were reviewed and verified by the authors, who take full responsibility for the scientific content, analysis, results, and conclusions of this work.
\end{acknowledgments}
\bibliography{references}{}

\begin{thebibliography}{}
\expandafter\ifx\csname natexlab\endcsname\relax\def\natexlab#1{#1}\fi
\providecommand{\url}[1]{\href{#1}{#1}}
\providecommand{\dodoi}[1]{doi:~\href{http://doi.org/#1}{\nolinkurl{#1}}}
\providecommand{\doeprint}[1]{\href{http://ascl.net/#1}{\nolinkurl{http://ascl.net/#1}}}
\providecommand{\doarXiv}[1]{\href{https://arxiv.org/abs/#1}{\nolinkurl{https://arxiv.org/abs/#1}}}

% type= article
\bibitem[{T.~M.~C. Abbott {et~al.}(2024)Abbott {et~al.}}]{DES:2024pwq}
Abbott, T. M.~C., {et~al.} 2024, \bibinfo{title}{{Dark Energy Survey: A 2.1{\%}
  measurement of the angular baryonic acoustic oscillation scale at redshift
  zeff=0.85 from the final dataset},} Phys. Rev. D, 110, 063515,
  \dodoi{10.1103/PhysRevD.110.063515}

% type= article
\bibitem[{M. Abdul~Karim {et~al.}(2025)Abdul~Karim {et~al.}}]{DESI:2025zgx}
Abdul~Karim, M., {et~al.} 2025, \bibinfo{title}{{DESI DR2 results. II.
  Measurements of baryon acoustic oscillations and cosmological constraints},}
  Phys. Rev. D, 112, 083515, \dodoi{10.1103/tr6y-kpc6}

% type= article
\bibitem[{J. Adamek {et~al.}(2015)Adamek, Clarkson, Durrer, \&
  Kunz}]{Adamek:2014gva}
Adamek, J., Clarkson, C., Durrer, R., \& Kunz, M. 2015, \bibinfo{title}{{Does
  small scale structure significantly affect cosmological dynamics?},} Phys.
  Rev. Lett., 114, 051302, \dodoi{10.1103/PhysRevLett.114.051302}

% type= article
\bibitem[{N. Aghanim {et~al.}(2020)Aghanim {et~al.}}]{Planck:2018vyg}
Aghanim, N., {et~al.} 2020, \bibinfo{title}{{Planck 2018 results. VI.
  Cosmological parameters},} Astron. Astrophys., 641, A6,
  \dodoi{10.1051/0004-6361/201833910}

% type= article
\bibitem[{J.~S. Alcaniz {et~al.}(2017)Alcaniz, Carvalho, Bernui, Carvalho, \&
  Benetti}]{Alcaniz:2016ryy}
Alcaniz, J.~S., Carvalho, G.~C., Bernui, A., Carvalho, J.~C., \& Benetti, M.
  2017, \bibinfo{title}{{Measuring baryon acoustic oscillations with angular
  two-point correlation function},} Fundam. Theor. Phys., 187, 11,
  \dodoi{10.1007/978-3-319-51700-1_2}

% type= article
\bibitem[{C. Boehm \& S. R{\"a}s{\"a}nen(2013)Boehm \&
  R{\"a}s{\"a}nen}]{Boehm:2013qqa}
Boehm, C., \& R{\"a}s{\"a}nen, S. 2013, \bibinfo{title}{{Violation of the FRW
  consistency condition as a signature of backreaction},} JCAP, 09, 003,
  \dodoi{10.1088/1475-7516/2013/09/003}

% type= article
\bibitem[{D. Brout {et~al.}(2022)Brout {et~al.}}]{Brout:2022vxf}
Brout, D., {et~al.} 2022, \bibinfo{title}{{The Pantheon+ Analysis: Cosmological
  Constraints},} Astrophys. J., 938, 110, \dodoi{10.3847/1538-4357/ac8e04}

% type= article
\bibitem[{T. Buchert(2000)Buchert}]{Buchert:1999er}
Buchert, T. 2000, \bibinfo{title}{{On average properties of inhomogeneous
  fluids in general relativity. 1. Dust cosmologies},} Gen. Rel. Grav., 32,
  105, \dodoi{10.1023/A:1001800617177}

% type= article
\bibitem[{T. Buchert(2001)Buchert}]{Buchert:2001sa}
Buchert, T. 2001, \bibinfo{title}{{On average properties of inhomogeneous
  fluids in general relativity: Perfect fluid cosmologies},} Gen. Rel. Grav.,
  33, 1381, \dodoi{10.1023/A:1012061725841}

% type= article
\bibitem[{T. Buchert(2008)Buchert}]{Buchert:2007ik}
Buchert, T. 2008, \bibinfo{title}{{Dark Energy from Structure: A Status
  Report},} Gen. Rel. Grav., 40, 467, \dodoi{10.1007/s10714-007-0554-8}

% type= article
\bibitem[{T. Buchert(2026)Buchert}]{Buchert:2026desi}
Buchert, T. 2026, \bibinfo{title}{Closure of averaged {E}instein equations by
  {DESI} data,} arXiv e-prints, arXiv:2611.31041,
  \dodoi{10.48550/arXiv.2611.31041}

% type= article
\bibitem[{T. Buchert \& S. R{\"a}s{\"a}nen(2012)Buchert \&
  R{\"a}s{\"a}nen}]{Buchert:2011sx}
Buchert, T., \& R{\"a}s{\"a}nen, S. 2012, \bibinfo{title}{{Backreaction in
  late-time cosmology},} Ann. Rev. Nucl. Part. Sci., 62, 57,
  \dodoi{10.1146/annurev.nucl.012809.104435}

% type= article
\bibitem[{S.-L. Cao {et~al.}(2018)Cao, Teng, Yu, Wan, \& Zhang}]{Cao:2017wlq}
Cao, S.-L., Teng, H.-Y., Yu, H.-R., Wan, H.-Y., \& Zhang, T.-J. 2018,
  \bibinfo{title}{{Testing backreaction effects with observational Hubble
  parameter data},} Eur. Phys. J. C, 78, 170,
  \dodoi{10.1140/epjc/s10052-018-5616-4}

% type= article
\bibitem[{A. Carr {et~al.}(2022)Carr, Davis, Scolnic, Said, Brout, Peterson, \&
  Kessler}]{Carr:2021lcj}
Carr, A., Davis, T.~M., Scolnic, D., {et~al.} 2022, \bibinfo{title}{{The
  Pantheon+ analysis: Improving the redshifts and peculiar velocities of Type
  Ia supernovae used in cosmological analyses},} Publ. Astron. Soc. Austral.,
  39, e046, \dodoi{10.1017/pasa.2022.41}

% type= book
\bibitem[{S.~M. Carroll(2004)Carroll}]{Carroll:2004st}
Carroll, S.~M. 2004, Spacetime and Geometry: An Introduction to General
  Relativity (San Francisco: Addison-Wesley)

% type= article
\bibitem[{G.~C. Carvalho {et~al.}(2020)Carvalho, Bernui, Benetti, Carvalho,
  de~Carvalho, \& Alcaniz}]{Carvalho:2017tuu}
Carvalho, G.~C., Bernui, A., Benetti, M., {et~al.} 2020, \bibinfo{title}{{The
  transverse baryonic acoustic scale from the SDSS DR11 galaxies},} Astropart.
  Phys., 119, 102432, \dodoi{10.1016/j.astropartphys.2020.102432}

% type= article
\bibitem[{C. Clarkson {et~al.}(2008)Clarkson, Bassett, \& Lu}]{Clarkson:2007pz}
Clarkson, C., Bassett, B., \& Lu, T. H.-C. 2008, \bibinfo{title}{{A general
  test of the Copernican Principle},} Phys. Rev. Lett., 101, 011301,
  \dodoi{10.1103/PhysRevLett.101.011301}

% type= article
\bibitem[{E. de~Carvalho {et~al.}(2021)de~Carvalho, Bernui, Avila, Novaes, \&
  Nogueira-Cavalcante}]{deCarvalho:2021azj}
de~Carvalho, E., Bernui, A., Avila, F., Novaes, C.~P., \& Nogueira-Cavalcante,
  J.~P. 2021, \bibinfo{title}{{BAO angular scale at zeff = 0.11 with the SDSS
  blue galaxies},} Astron. Astrophys., 649, A20,
  \dodoi{10.1051/0004-6361/202039936}

% type= article
\bibitem[{E. de~Carvalho {et~al.}(2018)de~Carvalho, Bernui, Carvalho, Novaes,
  \& Xavier}]{deCarvalho:2017xye}
de~Carvalho, E., Bernui, A., Carvalho, G.~C., Novaes, C.~P., \& Xavier, H.~S.
  2018, \bibinfo{title}{{Angular Baryon Acoustic Oscillation measure at
  $z=2.225$ from the SDSS quasar survey},} JCAP, 04, 064,
  \dodoi{10.1088/1475-7516/2018/04/064}

% type= article
\bibitem[{C. Desgrange {et~al.}(2019)Desgrange, Heinesen, \&
  Buchert}]{Desgrange:2019npu}
Desgrange, C., Heinesen, A., \& Buchert, T. 2019, \bibinfo{title}{{Dynamical
  spatial curvature as a fit to type Ia supernovae},} Int. J. Mod. Phys. D, 28,
  1950143, \dodoi{10.1142/S0218271819501438}

% type= article
\bibitem[{I.~M.~H. Etherington(1933)Etherington}]{Etherington:1933}
Etherington, I. M.~H. 1933, \bibinfo{title}{On the Definition of Distance in
  General Relativity,} Philosophical Magazine, 15, 761

% type= article
\bibitem[{D. Foreman-Mackey {et~al.}(2013)Foreman-Mackey, Hogg, Lang, \&
  Goodman}]{Foreman_Mackey_2013}
Foreman-Mackey, D., Hogg, D.~W., Lang, D., \& Goodman, J. 2013,
  \bibinfo{title}{{emcee: The MCMC Hammer},} Publ. Astron. Soc. Pac., 125, 306,
  \dodoi{10.1086/670067}

% type= article
\bibitem[{A. Heinesen \& T. Buchert(2020)Heinesen \&
  Buchert}]{Heinesen:2020sre}
Heinesen, A., \& Buchert, T. 2020, \bibinfo{title}{{Solving the curvature and
  Hubble parameter inconsistencies through structure formation-induced
  curvature},} Class. Quant. Grav., 37, 164001,
  \dodoi{10.1088/1361-6382/ab954b}

% type= book
\bibitem[{H. Jeffreys(1961)Jeffreys}]{Jeffreys:1961}
Jeffreys, H. 1961, Theory of Probability, 3rd edn. (Oxford: Oxford University
  Press)

% type= article
\bibitem[{R.~E. Kass \& A.~E. Raftery(1995)Kass \& Raftery}]{Kass:1995loi}
Kass, R.~E., \& Raftery, A.~E. 1995, \bibinfo{title}{{Bayes Factors},} J. Am.
  Statist. Assoc., 90, 773, \dodoi{10.1080/01621459.1995.10476572}

% type= article
\bibitem[{S.~M. Koksbang(2021)Koksbang}]{Koksbang:2021qqc}
Koksbang, S.~M. 2021, \bibinfo{title}{{Searching for signals of inhomogeneity
  using multiple probes of the cosmic expansion rate H(z)},} Phys. Rev. Lett.,
  126, 231101, \dodoi{10.1103/PhysRevLett.126.231101}

% type= article
\bibitem[{D. Kumar {et~al.}(2026)Kumar, Zheng, You, \& Qiang}]{Kumar:2026kbo}
Kumar, D., Zheng, J., You, Z.-Q., \& Qiang, D.-C. 2026, \bibinfo{title}{{From
  Nonparametric Distance Reconstruction to Testing the Etherington Relation and
  Cosmic Curvature Using 2D and 3D BAO Measurements},} Astrophys. J., 998, 174,
  \dodoi{10.3847/1538-4357/ae3a90}

% type= article
\bibitem[{J. Larena {et~al.}(2009)Larena, Alimi, Buchert, Kunz, \&
  Corasaniti}]{Larena:2008be}
Larena, J., Alimi, J.-M., Buchert, T., Kunz, M., \& Corasaniti, P.-S. 2009,
  \bibinfo{title}{{Testing backreaction effects with observations},} Phys. Rev.
  D, 79, 083011, \dodoi{10.1103/PhysRevD.79.083011}

% type= article
\bibitem[{N. Li \& D.~J. Schwarz(2007)Li \& Schwarz}]{Li:2007ci}
Li, N., \& Schwarz, D.~J. 2007, \bibinfo{title}{{On the onset of cosmological
  backreaction},} Phys. Rev. D, 76, 083011, \dodoi{10.1103/PhysRevD.76.083011}

% type= article
\bibitem[{C. Millard {et~al.}(2026)Millard, L'Huillier, \&
  Douspis}]{Millard:2026wnd}
Millard, C., L'Huillier, B., \& Douspis, M. 2026, \bibinfo{title}{{Model
  independent test of the FLRW metric and the curvature in light of DESI DR2},}
  JCAP, 08, 016, \dodoi{10.1088/1475-7516/2026/08/016}

% type= article
\bibitem[{M. Moresco {et~al.}(2020)Moresco, Jimenez, Verde, Cimatti, \&
  Pozzetti}]{Moresco:2020fbm}
Moresco, M., Jimenez, R., Verde, L., Cimatti, A., \& Pozzetti, L. 2020,
  \bibinfo{title}{{Setting the Stage for Cosmic Chronometers. II. Impact of
  Stellar Population Synthesis Models Systematics and Full Covariance Matrix},}
  Astrophys. J., 898, 82, \dodoi{10.3847/1538-4357/ab9eb0}

% type= article
\bibitem[{M. Moresco {et~al.}(2016)Moresco, Pozzetti, Cimatti, Jimenez,
  Maraston, Verde, Thomas, Citro, Tojeiro, \& Wilkinson}]{Moresco:2016mzx}
Moresco, M., Pozzetti, L., Cimatti, A., {et~al.} 2016, \bibinfo{title}{{A 6{\%}
  measurement of the Hubble parameter at $z\sim0.45$: direct evidence of the
  epoch of cosmic re-acceleration},} JCAP, 05, 014,
  \dodoi{10.1088/1475-7516/2016/05/014}

% type= article
\bibitem[{M. Moresco {et~al.}(2022)Moresco {et~al.}}]{Moresco:2022phi}
Moresco, M., {et~al.} 2022, \bibinfo{title}{{Unveiling the Universe with
  emerging cosmological probes},} Living Rev. Rel., 25, 6,
  \dodoi{10.1007/s41114-022-00040-z}

% type= article
\bibitem[{S. Perlmutter {et~al.}(1999)Perlmutter
  {et~al.}}]{SupernovaCosmologyProject:1998vns}
Perlmutter, S., {et~al.} 1999, \bibinfo{title}{{Measurements of $\Omega$ and
  $\Lambda$ from 42 High Redshift Supernovae},} Astrophys. J., 517, 565,
  \dodoi{10.1086/307221}

% type= article
\bibitem[{E.~R. Peterson {et~al.}(2022)Peterson {et~al.}}]{Peterson:2021hel}
Peterson, E.~R., {et~al.} 2022, \bibinfo{title}{{The Pantheon+ Analysis:
  Evaluating Peculiar Velocity Corrections in Cosmological Analyses with Nearby
  Type Ia Supernovae},} Astrophys. J., 938, 112,
  \dodoi{10.3847/1538-4357/ac4698}

% type= article
\bibitem[{S. R{\"a}s{\"a}nen(2009)R{\"a}s{\"a}nen}]{Rasanen:2008be}
R{\"a}s{\"a}nen, S. 2009, \bibinfo{title}{{Light propagation in statistically
  homogeneous and isotropic dust universes},} JCAP, 02, 011,
  \dodoi{10.1088/1475-7516/2009/02/011}

% type= article
\bibitem[{A.~G. Riess {et~al.}(1998)Riess
  {et~al.}}]{SupernovaSearchTeam:1998fmf}
Riess, A.~G., {et~al.} 1998, \bibinfo{title}{{Observational evidence from
  supernovae for an accelerating universe and a cosmological constant},}
  Astron. J., 116, 1009, \dodoi{10.1086/300499}

% type= article
\bibitem[{A.~G. Riess {et~al.}(2022)Riess {et~al.}}]{Riess:2021jrx}
Riess, A.~G., {et~al.} 2022, \bibinfo{title}{{A Comprehensive Measurement of
  the Local Value of the Hubble Constant with 1 km s$^{-1}$ Mpc$^{-1}$
  Uncertainty from the Hubble Space Telescope and the SH0ES Team},} Astrophys.
  J. Lett., 934, L7, \dodoi{10.3847/2041-8213/ac5c5b}

% type= article
\bibitem[{E. Rosenthal \& {\'E}.~{\'E}. Flanagan(2008)Rosenthal \&
  Flanagan}]{Rosenthal:2008hk}
Rosenthal, E., \& Flanagan, {\'E}.~{\'E}. 2008, \bibinfo{title}{Cosmological
  backreaction and spatially averaged spatial curvature,} \doarXiv{0809.2107}

% type= article
\bibitem[{D. Scolnic {et~al.}(2022)Scolnic {et~al.}}]{Scolnic:2021amr}
Scolnic, D., {et~al.} 2022, \bibinfo{title}{{The Pantheon+ Analysis: The Full
  Data Set and Light-curve Release},} Astrophys. J., 938, 113,
  \dodoi{10.3847/1538-4357/ac8b7a}

% type= article
\bibitem[{R. Trotta(2008)Trotta}]{Trotta:2008qt}
Trotta, R. 2008, \bibinfo{title}{{Bayes in the sky: Bayesian inference and
  model selection in cosmology},} Contemp. Phys., 49, 71,
  \dodoi{10.1080/00107510802066753}

% type= article
\bibitem[{Y.-H. Yao \& X.-H. Meng(2022)Yao \& Meng}]{Yao:2022znd}
Yao, Y.-H., \& Meng, X.-H. 2022, \bibinfo{title}{{Testing backreaction effects
  with type Ia supernova data and observational Hubble parameter data},} Phys.
  Dark Univ., 38, 101138, \dodoi{10.1016/j.dark.2022.101138}

\end{thebibliography}
\bibliographystyle{aasjournalv7}

\end{document}